\documentclass[aps,prb,twocolumn,10pt,superscriptaddress,amsmath,amssymb,floatfix,raggedbottom]{revtex4-2}

\usepackage[utf8]{inputenc}
\usepackage[english]{babel}

\usepackage{microtype}

\usepackage{txfonts}
\usepackage{txfontsb}

\usepackage{xcolor}
\usepackage{graphicx}

\usepackage{bm}

\usepackage{array}

\usepackage{hyperref}
\hypersetup{colorlinks,
	linkcolor={blue!75!black!80!yellow},
	citecolor={blue!75!black!80!yellow},
	urlcolor={blue!75!black!80!yellow}
}

\DeclareMathOperator{\Tr}{Tr}

\usepackage{braket}

\newcommand{\kpm}{\kappa_\pm}

\makeatletter
\@ifundefined{@mkpream@array@new}{}{%
 \let\revtex@mkpream\@mkpream@array@new
 \def\@mkpream@array@new#1{%
  \def\@startpbox##1{\unexpanded\expandafter{\expandafter\@startpbox\expandafter{##1}}}%
  \let\@endpbox\relax \let\do@row@strut\relax \let\ar@align@mcell\relax
  \revtex@mkpream{#1}}}
\makeatother

\begin{document}

\title{Competing Topological Superconducting and Charge-Density-Wave Orders in Chern Bands}

\author{Nabil Atlam}
\affiliation{Department of Physics, Northeastern University, Boston, Massachusetts 02115, USA}
\affiliation{Quantum Materials and Sensing Institute, Northeastern University, Burlington, Massachusetts 01803, USA}

\author{Gregory A. Fiete}
\affiliation{Department of Physics, Northeastern University, Boston, Massachusetts 02115, USA}
\affiliation{Quantum Materials and Sensing Institute, Northeastern University, Burlington, Massachusetts 01803, USA}

\author{Arun Bansil}
\affiliation{Department of Physics, Northeastern University, Boston, Massachusetts 02115, USA}
\affiliation{Quantum Materials and Sensing Institute, Northeastern University, Burlington, Massachusetts 01803, USA}
\date{\today}

\begin{abstract}
We investigate competing Kohn--Luttinger superconducting and charge-density-wave (CDW) orders in Chern bands, within a model of electrons in a periodic magnetic field with zero net flux and repulsive interactions. Using a one-loop functional renormalization group (FRG) and mean-field theory, we show that the Fermi liquid is destabilized toward chiral superconductivity, predominantly in the $f$-wave channel. Superconductivity competes with the CDW order, which dominates at fillings where the Fermi level is near the van Hove singularities and as the interaction strength increases. The quantum-geometric form factors play an important role in selecting the pairing channel and generally enhance the critical temperature. We also find that the $f$-wave states are mostly topological, with odd Bogoliubov--de Gennes Chern numbers and non-Abelian vortices that host Majorana zero modes. Our work is relevant to chiral superconductivity in spin- and valley-polarized bands, such as those in rhombohedral graphene and twisted bilayer MoTe$_2$.
\end{abstract}

\maketitle
\section{Introduction}
\label{sec:intro}
Moir\'e materials with correlated Chern bands host fractional quantum anomalous Hall states at zero magnetic field~\cite{Cai2023,Zeng2023,Park2023,Xu2023,Lu2024} as well as superconductivity~\cite{Xia2025,Guo2025,XuF2025, Schrade2024,Qin2025,Fischer2025}, which has also been found in multilayer graphene systems~\cite{Zhou2022BBG, Zhang2023BBG, Li2024BBG, Holleis2025BBG, Chen2019ABCmoire, Zhou2021RTG, Choi2025R4G, Han2025chiral, Seo2026family, Xie2026PRL, Zheng2026R7G}. Intriguingly, in rhombohedral tetralayer and pentalayer graphene, superconductivity emerges from a spin- and valley-polarized metallic state (a quarter metal) with broken time-reversal symmetry~\cite{Han2025chiral}. In a quarter metal, the orbital part of the Cooper-pair wavefunction is antisymmetric, so $s$-wave pairing is forbidden. It is therefore natural to consider chiral $p$- and $f$-wave superconductivity~\cite{Kallin2016}.

Cooper pairing can emerge from purely repulsive interactions, as first shown in three-dimensional Fermi liquids by Kohn and Luttinger~\cite{Kohn1965} and later developed in two dimensions by Chubukov~\cite{Chubukov1993} and Raghu, Kivelson and Scalapino~\cite{Raghu2010}. More recently, interest in superconductivity from repulsive interactions has been reignited by the unconventional superconductivity discovered in moir\'e materials and multilayer graphene~\cite{Isobe2018,Kennes2018,Gonzalez2019,Chatterjee2022,Schrade2024,Fischer2025,Chou2024,Guerci2025,Wang2025,Tavakol2026,Fonseca2026}. Previous works examined superconductivity within the random phase approximation (RPA)~\cite{Ghazaryan2021,Cea2022,Geier2026,Jahin2026,Shavit2025,Xu2025,Zou2026}. However, it is hard to justify the RPA for flavor-polarized moir\'e bands, because it is controlled only in the large-flavor limit~\cite{Ghazaryan2021,Jahin2026,Dong2025}. Additionally, the RPA does not include the feedback between the particle-particle and particle-hole channels, and thus the competition between particle-hole orders (such as charge-density waves and stripes) and superconductivity cannot be analyzed on an equal footing. Some works suggest that quantum geometry enhances Kohn--Luttinger superconductivity~\cite{Shavit2025,Jahin2026,Zou2026}, but whether this enhancement survives beyond the RPA and in competition with other orders remains an open question. It is also of interest to understand the landscape of and the mechanisms underlying chiral superconductivity arising in topological bands in both the strong and weak coupling regimes. 

In this work, we investigate the mechanism driving chiral superconductivity in spin- and valley-polarized moir\'e Chern bands, using a minimal model for electrons in a periodic magnetic field with zero net flux per unit cell~\cite{Taillefumier2008, Tahir2020,Paul2023,Abouelkomsan2025}. We employ the functional renormalization group (FRG) method~\cite{Metzner2012} together with a mean-field analysis~\cite{Reiss2007,Wang2014} to identify the competing instabilities, the pairing mechanism, and the role of quantum geometry in shaping the leading instability and the critical temperature. Within the mean-field theory, we also compute the Bogoliubov--de Gennes (BdG) Chern numbers, showing that the superconductors we find are topological.

We believe that our results hold more generally for spin- and valley-polarized bands at weak and intermediate coupling. While the quarter metal of rhombohedral $n$-layer graphene with $n\geq4$, from which superconductivity emerges~\cite{Han2025chiral}, is strongly interacting, recent works analyze it with one-loop renormalization-group methods~\cite{Gil2026,Murshed2026,Zhao2026}, and Ref.~\cite{Zhao2026} suggests that particle-hole fluctuations play an important role in the pairing.
\begin{figure}[t]
\includegraphics[width=\columnwidth]{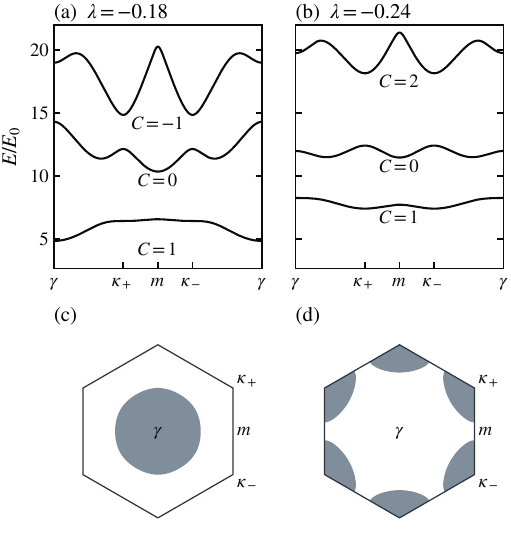}
\caption{(a,b) Lowest three bands of Eq.~\eqref{eq:H0} for $\lambda=-0.18$ and $-0.24$, along with their Chern numbers $C$. (c,d) Fermi sea of the lowest band at filling $0.3$ in the first Brillouin zone. At $\lambda=-0.18$, the Fermi sea is a pocket around $\gamma$, while at $\lambda=-0.24$, it consists of two pockets around $\kpm$.}
\label{fig:bands}
\end{figure}

Our paper is organized as follows. Section~\ref{sec:model} introduces the model.  Sec.~\ref{sec:methods} describes the functional renormalization group, the mean-field theory, and the critical-temperature analysis. Section~\ref{sec:results} presents the phase diagrams, the role of quantum geometry encoded in the Bloch form factors, the pairing mechanism, and the topology and transition temperatures of the superconductors. Finally, in Sec.~\ref{sec:conclusion}, we summarize our findings and provide an outlook.

\section{Model}
\label{sec:model}
We consider a model for spinless electrons with charge $-e$ and mass $m$ in a periodic magnetic field with zero net flux per moir\'e unit cell~\cite{Taillefumier2008, Abouelkomsan2025},
\begin{equation}
H_0=\frac{( \mathbf{p}+e\mathbf{A})^2}{2m},\ \nabla\times \mathbf{A}=2 B_0\sum_{i=1}^{3}\cos\left(\mathbf{G}_i\cdot\mathbf{r}\right)\hat{\mathbf{z}},
\label{eq:H0}
\end{equation}
with $\mathbf{G}_1= g\begin{pmatrix}
    1/2, & \sqrt{3}/2
\end{pmatrix}$, $\mathbf{G}_2=-g\begin{pmatrix}
    1, & 0
\end{pmatrix}$, $\mathbf{G}_3=-\mathbf{G}_1-\mathbf{G}_2$, $g=4\pi/(\sqrt{3} a_0)$, where $a_0$ is the magnetic-field period. Equation~\eqref{eq:H0} has one dimensionless parameter, $\lambda = 2\pi B_0/(\Phi_0 g^2) = eB_0/(\hbar g^2)$, where $\Phi_0 = h/e$ is the magnetic flux quantum and $B_0$ is the Fourier amplitude of the magnetic field. Additionally, $H_0$ is invariant under sixfold rotations and breaks time-reversal symmetry. We use Gaussian units with $c = 1$ throughout.

For $-0.25\le\lambda\le-0.16$, the lowest band has Chern number $C=+1$ and is separated from the next band by at least $2.5E_0$, where $E_0 = \hbar^2/ma_0^2$ is the kinetic energy scale. This band is flattest at $\lambda=-0.22$, where its bandwidth is $W=0.27E_0$. There it is also close to an ideal Chern band~\cite{Roy2014,Claassen2015,WangJ2021}, with $(2\pi)^{-1}\int\Tr g=1.06$, where
\begin{equation}\label{eq:metric}
    g_{ab}(\mathbf{k})=\mathrm{Re}\big[\langle\partial_{k_a}u_{\mathbf{k}}|\partial_{k_b}u_{\mathbf{k}}\rangle-\langle\partial_{k_a}u_{\mathbf{k}}|u_{\mathbf{k}}\rangle\langle u_{\mathbf{k}}|\partial_{k_b}u_{\mathbf{k}}\rangle\big]
\end{equation}
is the quantum (Fubini--Study) metric~\cite{Provost1980}. At $\lambda_c=-0.218$, the band minimum moves away from the Brillouin zone center $\gamma$ to its corners $\kpm$, so at low filling $\nu$ the Fermi sea is a pocket around $\gamma$ or two pockets around $\kpm$ [Fig.~\ref{fig:bands}(c,d)].

The electrons interact through
\begin{equation}\label{eq:coulomb_interaction}
    H_{\mathrm{int}} = \frac{1}{2A} \sum_{\mathbf{q} \neq 0} v(\mathbf{q}) \, \mathopen{:}\overline{\rho}(\mathbf{q})\overline{\rho}(-\mathbf{q})\mathclose{:},
\end{equation}
where $A$ is the sample area and $v(q)=\frac{2\pi e^2\tanh(qd)}{\epsilon q}$ is the dual-gate-screened Coulomb potential, with the two metallic gates placed at a distance $d=4a_0$ above and below the layer~\cite{Qin2023RTG,Wagner2024BBG}. Here $\overline{\rho}(\mathbf{q})$ is the wavevector dependent density operator given below in Eq.~\eqref{eq:density_operator}. The interaction strength relative to the kinetic energy scale is set by the dimensionless parameter
\begin{equation}
\alpha=\frac{e^{2}/(\epsilon a_0)}{\hbar^{2}/(m a_0^{2})}=\frac{a_0}{a_B},
\label{eq:alpha}
\end{equation}
where $a_B=\epsilon\hbar^2/me^2$ is the effective Bohr radius and $\epsilon$ is the dielectric constant.
Equation~\eqref{eq:coulomb_interaction} uses the density operator projected onto the lowest $N$ bands,
\begin{equation}\label{eq:density_operator}
    \overline{\rho}(\mathbf{q}) = \sum_{m,n=1}^{N} \sum_{\mathbf{k}} \Lambda_{mn}(\mathbf{k},\mathbf{q})\, \mathrm{d}^{\dagger}_{m}([\mathbf{k}+\mathbf{q}])\, \mathrm{d}_{n}(\mathbf{k}),
\end{equation}
where $\mathrm{d}_n([\mathbf{k}])$ annihilates an electron in band $n$ with momentum $\mathbf{k}$ in the first Brillouin zone, $[\mathbf{k}+\mathbf{q}]$ is $\mathbf{k}+\mathbf{q}$ folded back into this zone, and $\Lambda_{mn}(\mathbf{k},\mathbf{q})=\langle\psi_{m,\mathbf{k}+\mathbf{q}}|e^{i\mathbf{q}\cdot\mathbf{r}}|\psi_{n,\mathbf{k}}\rangle$ are the form factors of the Bloch states $\psi_{n,\mathbf{k}}$ in the periodic gauge, $\psi_{n,\mathbf{k}+\mathbf{Q}}=\psi_{n,\mathbf{k}}$.

Our model is closely related to the continuum model for spin-valley-polarized twisted bilayer MoTe$_2$. In the adiabatic approximation, the layer-pseudospin texture in real space gives rise to an effective magnetic field whose net flux per moir\'e unit cell satisfies $|\Phi|=\Phi_0$~\cite{Wu2019,Paul2023,Morales2024,Shi2024}. Here we instead set the net flux per unit cell to zero.
\section{Methods}
\label{sec:methods}
\subsection{Functional renormalization group}
\label{sec:frg}
To gain insight into the superconducting instabilities in our model, we solve the one-loop renormalization-group (RG) flow equations of the full two-particle vertex of the lowest band~\cite{Metzner2012,Husemann2009}. In this approach, we consider the one-particle-irreducible (1PI) effective action~\cite{Wetterich1993, Salmhofer2001},
\begin{align}
\Gamma^{\mathrm{1PI}}_{\Lambda}
\simeq{}&
-\sum_k
\overline{\mathrm{d}}(k)
\mathrm{G}^{-1}_{\Lambda}(k)
\mathrm{d}(k)
+\frac{1}{4N_s \beta}
\sum_{k_1,k_2,k_3,k_4}
\delta_{k_1+k_2,k_3+k_4}
\nonumber\\
&\quad\times
\Gamma_{\Lambda}(k_1,k_2,k_3,k_4)
\,
\overline{\mathrm{d}}(k_1)
\overline{\mathrm{d}}(k_2)
\mathrm{d}(k_4)
\mathrm{d}(k_3).
\end{align}
Here, $N_s$ is the number of cells, $k=(i\omega_n,\mathbf{k})$ combines the fermionic Matsubara frequency and crystal momentum, and $\mathrm{d}$ and $\overline{\mathrm{d}}$ are the Grassmann fields of the lowest band. $\Gamma_{\Lambda}$ is the antisymmetrized 1PI four-point vertex, and $\mathrm{G}_{\Lambda}\left(i\omega_n, \mathbf{k}\right) = \Theta\left(|\omega_n|-\Lambda\right)/\left[i\omega_n -\xi_{\mathbf{k}}-\Sigma_{\Lambda}(\mathbf{k})\right]$ is the regularized single-particle Green's function. Here $\xi_{\mathbf{k}}$ is the lowest-band energy relative to the chemical potential, $\Sigma_{\Lambda}(\mathbf{k})$ is the self-energy, and $\Lambda$ is the infrared-cutoff scale.

In this work, we only consider the 1PI action up to fourth order in the Grassmann fields. We initialize the RG flow at $\Lambda=\Lambda_0$ with the bare antisymmetrized interaction vertex, obtained by inserting the projected density operator $\overline{\rho}$, defined in Eq.~\eqref{eq:density_operator} with $N=1$, into the bare interaction of Eq.~\eqref{eq:coulomb_interaction} and antisymmetrizing,
\begin{align}
&\Gamma_{\Lambda_0}
(\mathbf k_1,\mathbf k_2;\mathbf k_3,\mathbf k_4)
=\frac{1}{A_{\rm uc}}\sum_{\mathbf G}
v(\mathbf k_3-\mathbf k_1+\mathbf G)
\nonumber\\
&\qquad\times
\Lambda_{11}(\mathbf k_3,\mathbf k_1-\mathbf k_3-\mathbf G)
\nonumber\\
&\qquad\times
\Lambda_{11}(\mathbf k_2,\mathbf k_1-\mathbf k_3-\mathbf G)^*
-(\mathbf k_3\leftrightarrow\mathbf k_4),
\label{eq:Vfrg}
\end{align}
where $A_{\mathrm{uc}}$ is the unit-cell area and $\Lambda_{11}$ is the form factor of the lowest band. Additionally, we initialize the self-energy with the first-order Hartree--Fock contribution from Matsubara frequencies $|\omega|>\Lambda_0$. At zero temperature, this gives
\begin{align}
\Sigma_{\Lambda_0}\left(\mathbf{k}\right) \simeq \frac{1}{N_{\mathrm{s}}}\sum_{\mathbf{p}} \Gamma_{\Lambda_0}\left(\mathbf{k}, \mathbf{p}, \mathbf{k}, \mathbf{p}\right) \left[\frac{1}{2} - \frac{1}{\pi}\arctan \left(\frac{\xi_{\mathbf{p}}}{\Lambda_0}\right)\right],
\end{align}
where $\Gamma_{\Lambda_0}$ is the bare antisymmetrized vertex; see Appendix~\ref{app:selfenergy}.
We then lower the infrared cutoff by including fluctuating modes with progressively lower frequencies. In the one-loop approximation with a frequency-independent vertex, this flow generates corrections to the initial bare vertex, which diverge at a critical scale $\Lambda_{\mathrm{c}}$ if the Fermi liquid is unstable. To better understand and classify the possible singularities, we follow Husemann and Salmhofer~\cite{Husemann2009} and express the vertex $\Gamma_{\Lambda}$ as $\Gamma_{\Lambda} = \Gamma_{\Lambda_0} + \mathcal{F}^{\mathrm{PP}}_{\Lambda}+ \mathcal{F}^{\mathrm{PH}}_{\Lambda} + \mathcal{F}^{\mathrm{cPH}}_{\Lambda}$. Here $\mathcal{F}^{X}_{\Lambda}$, which vanishes at $\Lambda_0$, is the correction generated in the $X$ = particle-particle (PP), particle-hole (PH), or crossed particle-hole (cPH) channel. Each channel is a function of three independent momentum variables, $\mathcal{F}^X = \mathcal{F}^X(\mathbf{q}_X, \mathbf{k}, \mathbf{k}')$, where $\mathbf{q}_X$ is the momentum carried by the loop of channel $X$. This momentum is the center-of-mass (CM) momentum of the Cooper pair, $\mathbf{q}_{\mathrm{P}} = \mathbf{k}_1 + \mathbf{k}_2$, in the PP channel, and the momentum transfer $\mathbf{q}_{\mathrm{D}} = \mathbf{k}_1 - \mathbf{k}_3$ in the PH channel and $\mathbf{q}_{\mathrm{C}} = \mathbf{k}_1 - \mathbf{k}_4$ in the cPH channel.

With the following parameterizations of $\Gamma_{\Lambda}$,
\begin{align}\label{eq:channels}
\Gamma^{\mathrm{PP}}_{\Lambda}(\mathbf{q};\mathbf{k},\mathbf{k}')&\equiv\Gamma_{\Lambda}(\mathbf{k},\mathbf{q}-\mathbf{k},\mathbf{k}',\mathbf{q}-\mathbf{k}'),\nonumber\\
\Gamma^{\mathrm{PH}}_{\Lambda}(\mathbf{q};\mathbf{k},\mathbf{k}')&\equiv\Gamma_{\Lambda}(\mathbf{k},\mathbf{k}'-\mathbf{q},\mathbf{k}-\mathbf{q},\mathbf{k}'),\\
\Gamma^{\mathrm{cPH}}_{\Lambda}(\mathbf{q};\mathbf{k},\mathbf{k}')&\equiv\Gamma_{\Lambda}(\mathbf{k},\mathbf{k}'-\mathbf{q},\mathbf{k}',\mathbf{k}-\mathbf{q}), \nonumber
\end{align}
the one-loop RG flow equations read
\begin{equation}\label{eq:vertex_flow}
\partial_{\Lambda}\mathcal{F}^{X}_{\Lambda}(\mathbf{q};\mathbf{k},\mathbf{k}')=\frac{c_X}{N_{\mathrm{s}}}\sum_{\mathbf{p}}\Gamma^{X}_{\Lambda}(\mathbf{q};\mathbf{k},\mathbf{p})\,L^{X}_{\Lambda}(\mathbf{q};\mathbf{p})\,\Gamma^{X}_{\Lambda}(\mathbf{q};\mathbf{p},\mathbf{k}'),
\end{equation}
with $c_{\mathrm{PP}}=1/2$, $c_{\mathrm{PH}}=-1$, and $c_{\mathrm{cPH}}=1$. Here $L^{\mathrm{PP}}_{\Lambda}(\mathbf{q};\mathbf{p})=\frac{1}{2\pi}\sum_{\omega=\pm\Lambda}\mathrm{G}(i\omega,\mathbf{p})\,\mathrm{G}(-i\omega,\mathbf{q}-\mathbf{p})$ and $L^{\mathrm{cPH}}_{\Lambda}=L^{\mathrm{PH}}_{\Lambda}(\mathbf{q};\mathbf{p})=\frac{1}{2\pi}\sum_{\omega=\pm\Lambda}\mathrm{G}(i\omega,\mathbf{p})\,\mathrm{G}(i\omega,\mathbf{p}-\mathbf{q})$ are the loops of the modes at the IR cutoff. Only $\mathbf{q}$ flows through the loop, and the loop is the only factor that can become singular as $\Lambda\to0$, so $\mathcal{F}^{X}_{\Lambda}$ becomes singular only in its dependence on $\mathbf{q}$~\cite{Husemann2009}.

We integrate Eq.~\eqref{eq:vertex_flow}, starting from the bare vertex at a high-energy scale $\Lambda_0 = 10^3W$, with $W$ the width of the lowest band, until a vertex contribution diverges at the scale $\Lambda_c\sim T_c$, signaling a phase transition to an ordered state, or until the energy cutoff reaches $\Lambda_{\mathrm{min}}= 10^{-3}W$.

\subsection{Mean-field theory and Bogoliubov--de Gennes Chern number}
\label{sec:mf}
Because the solution of the flow equations diverges at the critical scale $\Lambda_{\mathrm{c}}$, the
ordered state below $\Lambda_{\mathrm{c}}$ cannot be investigated within this framework. Following Refs.~\cite{Reiss2007,Wang2014}, we consider the renormalized interaction at a cutoff scale $\Lambda_{\mathrm{MF}}$ slightly above $\Lambda_{\mathrm{c}}$ and use it in a mean-field gap equation for the modes below $\Lambda_{\mathrm{MF}}$,
\begin{align}
\Delta( \mathbf{k})={}&-\frac{1}{2N_{\mathrm{s}}}\sum_{\mathbf{k}'}\Gamma_{\Lambda_{\mathrm{MF}}}(\mathbf{k},-\mathbf{k}, \mathbf{k}',-\mathbf{k}')
\nonumber\\
&\times
\Big[\frac{\tanh(E_{\mathbf{k}'}/2T)}{2E_{\mathbf{k}'}}-\mathcal{B}_{\Lambda_{\rm MF}}(\varepsilon_{\mathbf{k}'})\Big]\Delta(\mathbf{k}'),
\label{eq:gapmf}
\end{align}
where $\Delta(\mathbf{k})$ is the order parameter, $E_{\mathbf{k}}=(\varepsilon_{\mathbf{k}}^2+|\Delta(\mathbf{k})|^2)^{1/2}$ is the quasiparticle energy, and $\varepsilon_{\mathbf{k}}\equiv\varepsilon_{\Lambda_{\mathrm{MF}}\mathbf{k}}$ are the renormalized energy eigenvalues of the lowest band. To avoid counting the pair fluctuations above $\Lambda_{\rm MF}$ twice, we subtract their pair bubble $\mathcal{B}_{\Lambda_{\mathrm{MF}}}(\varepsilon)=\arctan(|\varepsilon|/\Lambda_{\mathrm{MF}})/(\pi|\varepsilon|)$ from the kernel of the gap equation, which then contains only the pair fluctuations of the modes below $\Lambda_{\mathrm{MF}}$.

Equation~\eqref{eq:gapmf} is then solved self-consistently at $T=0$ to obtain the gap function
$\Delta(\mathbf{k})$, which is substituted into the mean-field Hamiltonian
\begin{equation}\label{eq:mf_hamiltonian}
\begin{split}
\mathcal{H}_{\mathrm{MF}} ={}& \frac{1}{2}\sum_{\mathbf{k}} \Psi^{\dagger}_{\mathbf{k}} \mathcal{H}_{\mathrm{BdG}}(\mathbf{k}) \Psi_{\mathbf{k}} + \frac{1}{2}\sum_{\mathbf{k}}\sum_{m=1}^{N}\xi_{m,\mathbf{k}}\\
&{}- \frac{1}{2}\sum_{\mathbf{k},\mathbf{k}'}\Delta^{\star}(\mathbf{k})\,\big[\mathcal{K}^{-1}\big]_{\mathbf{k}\mathbf{k}'}\,\Delta(\mathbf{k}')+ \frac{1}{2}\sum_{\mathbf{k}}\mathcal{B}_{\Lambda_{\mathrm{MF}}}(\xi_{\mathbf{k}})\,|\Delta(\mathbf{k})|^{2},
\end{split}
\end{equation}
where $\mathcal{K}_{\mathbf{k}\mathbf{k}'}=\Gamma_{\Lambda_{\mathrm{MF}}}(\mathbf{k},-\mathbf{k},\mathbf{k}',-\mathbf{k}')/2N_{\mathrm{s}}$ is the kernel of
Eq.~\eqref{eq:gapmf}, inverted in the subspace spanned by its eigenvectors with negative (attractive) eigenvalues, and
\begin{equation*}
    \Psi_{\mathbf{k}}=\bigoplus_{m=1}^{N} \begin{bmatrix}
        \sum_{\mathbf{Q}}\mathrm{U}^{\star}_{\mathbf{Q},m}(\mathbf{k})\,\mathrm{f}_{\mathbf{Q}}(\mathbf{k}) & \sum_{\mathbf{Q}} \mathrm{U}_{\mathbf{Q}, m}(-\mathbf{k}) \mathrm{f}_{\mathbf{Q}}^{\dagger}(-\mathbf{k})
    \end{bmatrix}
\end{equation*}
is the $2N$-dimensional Nambu spinor with $N$ the number of bands, $\mathrm{f}_{\mathbf{Q}}(\mathbf{k})$ is the electron's annihilation operator in the orbital basis, and $\mathrm{U}_{\mathbf{Q}, m}$ is the Bloch wavefunction. The BdG Hamiltonian reads
\begin{equation}\label{eq:bdg_ham_2N}
\mathcal{H}_{\mathrm{BdG}}(\mathbf{k})=\bigoplus_{m=1}^{N}\begin{bmatrix}\xi_{m,\mathbf{k}} & \Delta_m(\mathbf{k})\\
\Delta^{\star}_m(\mathbf{k}) & -\xi_{m,-\mathbf{k}}\end{bmatrix},
\end{equation}
where $\Delta_1 = \Delta$ and, with pairing only within the lowest band, $\Delta_{m}=0$ for all $m\geq2$. Each band contributes two branches
of Eq.~\eqref{eq:bdg_ham_2N}: for the lowest band the Bogoliubov bands $\pm E_{\mathbf{k}}$, with
$E_{\mathbf{k}}=(\xi_{1,\mathbf{k}}^2+|\Delta_1(\mathbf{k})|^2)^{1/2}$ (using $\xi_{m,-\mathbf{k}}=\xi_{m,\mathbf{k}}$), and
for each higher band its electron band $\xi_{m,\mathbf{k}}>0$ and the hole band $-\xi_{m,-\mathbf{k}}<0$, which is occupied. In the plane-wave basis, the projector onto the negative-energy states of $\mathcal{H}_{\mathrm{BdG}}$ is
\begin{equation}
\Pi^-_{\mathrm{BdG}}(\mathbf{k})=\ket{\Phi_{\mathbf{k}}}\bra{\Phi_{\mathbf{k}}}
+0_N\oplus\left(\openone_N-\ket{u^{\star}_{1}(-\mathbf{k})}\bra{u^{\star}_{1}(-\mathbf{k})}\right),
\end{equation}
where $\ket{\Phi_{\mathbf{k}}}=(a_{\mathbf{k}}\ket{u_1(\mathbf{k})},\,b_{\mathbf{k}}\ket{u^{\star}_1(-\mathbf{k})})$ is the
negative-energy Bogoliubov state of the lowest band, $(a_{\mathbf{k}},b_{\mathbf{k}})$ being the lower eigenvector of the
$m=1$ block of Eq.~\eqref{eq:bdg_ham_2N}, and the second term projects onto the holes of the higher bands.

To understand whether the superconductors we have found are topological, we calculate the total Chern number of the occupied Bogoliubov states~\cite{Avron1983,Read2000}, which include the higher hole bands,
\begin{equation}\label{eq:bdg-chern}
    \mathcal{C}_{\mathrm{BdG}} = \frac{i}{2\pi} \int d^2k \, \operatorname{Tr}\left(\Pi^-_{\mathrm{BdG}}(\mathbf{k})\left[\partial_{k_x}\Pi^-_{\mathrm{BdG}}(\mathbf{k}), \partial_{k_y}\Pi^-_{\mathrm{BdG}}(\mathbf{k})\right]\right).
\end{equation}
Crucially, the BdG Chern number $\mathcal{C}_{\mathrm{BdG}}$ in Eq.~\eqref{eq:bdg-chern} is quantized whenever the quasiparticle gap, $\Delta_0 \equiv \operatorname{min}_{\mathbf{k}} E_{\mathbf{k}}$, is nonzero.
\subsection{The Berezinskii--Kosterlitz--Thouless transition and $T_{\mathrm{c}}$}
\label{sec:bkt}
Two-dimensional superconductors host topological excitations---vortices and antivortices---that are bound into neutral pairs at low temperatures and unbind at the Berezinskii--Kosterlitz--Thouless temperature $T_{\mathrm{BKT}}$~\cite{Berezinskii1971,Berezinskii1972,KosterlitzThouless1973,Beasley1979,HalperinNelson1979}. This temperature is set by the superfluid stiffness $D_{\mathrm{s}}$ according to the Nelson--Kosterlitz universal relation~\cite{Nelson1977}
\begin{equation}\label{eq:tbkt}
k_{\mathrm{B}}T_{\mathrm{BKT}}=\frac{\pi\hbar^{2}}{8e^{2}}\sqrt{\det\left[D_{\mathrm{s}}(T_{\mathrm{BKT}})\right]}.
\end{equation}
The superfluid weight $D_{\mathrm{s}}$ controls the Meissner response of the superconductor to a uniform static vector potential, $j_a=-\left[D_{\mathrm{s}}\right]_{ab}A_b$~\cite{Scalapino1993}, and is given by $\left[D_{\mathrm{s}}\right]_{ab}=\frac{1}{S}\frac{\partial^2\mathcal{F}}{\partial A_a\partial A_b}\Big|_{\mathbf{A}=0}$, with $S$ the area of the sample and $\mathcal{F}(\mathbf{A})$ the free energy of the superconductor. $D_{\mathrm{s}}$ can be approximated by the superfluid stiffness of the mean-field state, obtained from the Hamiltonian in Eq.~\eqref{eq:mf_hamiltonian}, with $\mathbf{k}\to\mathbf{k}-e\mathbf{A}/\hbar$ in the band energies and Bloch eigenvectors.

Because the condensate $\Delta$ in Eq.~\eqref{eq:mf_hamiltonian} is uniform in space (i.e. it does not depend on the Cooper pair's center-of-mass coordinate), Eq.~\eqref{eq:mf_hamiltonian} does not include vortex degrees of freedom, and thus the stiffness includes only screening by the thermal excitation of Bogoliubov quasiparticles, along with the vertex corrections that include effects from quantum geometry.

With this caveat, the bare value of the superfluid weight is $D^{(0)}_{\mathrm{s}} = D_{\mathrm{conv}} + \delta D_{\mathrm{s}}$, where
\begin{equation}\label{eq:Dconv}
\begin{split}
\left[D_{\mathrm{conv}}\right]_{ab}={}&\frac{e^{2}}{\hbar^{2}S}\sum_{\mathbf{k}}\bigg[\frac{\partial^{2}\xi_{\mathbf{k}}}{\partial k_a\,\partial k_b}\,n_{\mathbf{k}}-\frac{\partial\xi_{\mathbf{k}}}{\partial k_a}\frac{\partial\xi_{\mathbf{k}}}{\partial k_b}\left(-\frac{\partial f}{\partial E}\right)_{E=E_{\mathbf{k}}}\bigg],
\end{split}
\end{equation}
is the conventional contribution~\cite{Scalapino1993,Liang2017}, $\delta D_{\mathrm{s}}$ includes vertex corrections and $f(E) = \frac{1}{e^{\beta E}+1}$ is the Fermi occupation factor. For Hubbard-like interactions with uniform pairing in an isolated band, if the dependence of the renormalized interaction on the center-of-mass momentum of the Cooper pairs is neglected, except through the Bloch form factors, $\delta D_{\mathrm{s}}$ reduces to the quantum-geometric contribution to the superfluid weight~\cite{Peotta2015,Liang2017,Huhtinen2022,Torma2022},
\begin{equation}\label{eq:Dgeom}
\left[\delta D_{\mathrm{s}}\right]_{ab}=\frac{e^{2}}{\hbar^{2}S}\sum_{\mathbf{k}}\frac{|\Delta(\mathbf{k})|^{2}}{E_{\mathbf{k}}}\tanh\Biggl(\frac{E_{\mathbf{k}}}{2k_{\mathrm{B}}T}\Biggr)\,g_{ab}(\mathbf{k}),
\end{equation}
where $g_{ab}$ is the quantum metric [Eq.~\eqref{eq:metric}] of the lowest band. In our model, however, the bare interaction is the long-range, gate-screened Coulomb potential, the gap depends strongly on momentum, and the renormalized interaction acquires a pronounced dependence on the center-of-mass momentum of the Cooper pairs. Equation~\eqref{eq:Dgeom} thus captures only one part of the superfluid weight, the quantum-metric contribution of the lowest band, and omits the vertex corrections, which also depend on the quantum geometry. In this paper, we keep the quantum-geometric contribution of Eq.~\eqref{eq:Dgeom} as an estimate and drop the remaining vertex corrections, leaving their full treatment to future work.

To include the screening by bound vortex--antivortex pairs, we employ the Kosterlitz renormalization-group equations~\cite{Kosterlitz1974},
\begin{align}
\frac{dK^{-1}}{d\ell}&=4\pi^{3}y^{2},\nonumber\\
\frac{dy}{d\ell}&=(2-\pi K)\,y.
\label{eq:kosterlitz}
\end{align}
These equations are obtained by increasing the vortex-core size $a$, which acts as an ultraviolet cutoff, to $ae^{d\ell}$ and integrating out the vortex--antivortex dipoles with separations between $a$ and $ae^{d\ell}$. These dipoles in turn screen the stiffness, whose bare value---the initial condition of Eq.~\eqref{eq:kosterlitz}---is set by the mean-field superfluid stiffness $D^{(0)}_{\mathrm{s}}$, $K_0=\hbar^{2}\sqrt{\det D^{(0)}_{\mathrm{s}}(T)}/4e^{2}k_{\mathrm{B}}T$. Equation~\eqref{eq:kosterlitz} also describes the flow of the vortex fugacity $y$, whose initial condition is $y_0=e^{-E_{\mathrm{c}}/k_{\mathrm{B}}T}$, where $E_{\mathrm{c}}$ is the vortex-core energy. We take $E_{\mathrm{c}}=\pi^{2}J_0/2$ from the Villain model~\cite{Villain1975}, with $J_0=k_{\mathrm{B}}TK_0$ the bare phase stiffness.

\section{Results}
\label{sec:results}
\subsection{Phase diagrams}
\label{sec:phase}
\begin{figure*}[t]
\includegraphics[width=\textwidth]{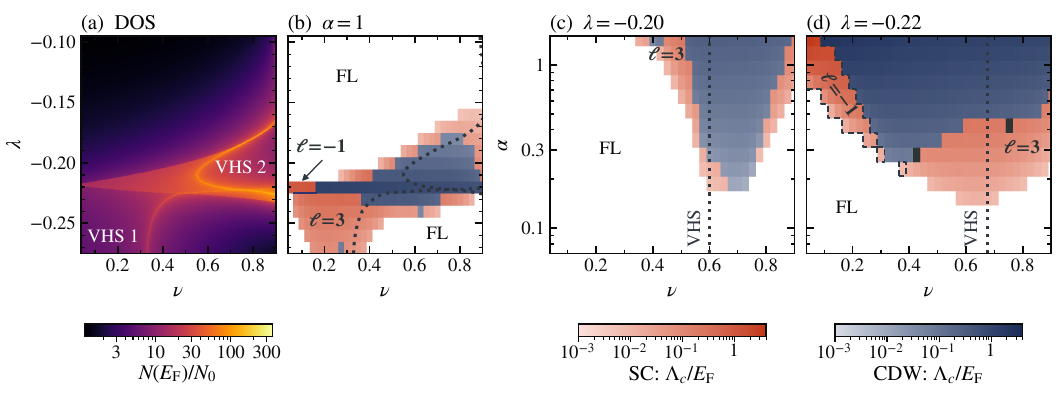}
\caption{Leading FL instabilities versus the filling $\nu$ of the lowest Chern ($\mathrm{C}=1$) band with gates at $d=4a_0$. (a)~Density of states (DOS) of the bare band at the Fermi level, $N(E_{\mathrm{F}})$, in units of the Fermi-gas value $N_0=m/2\pi\hbar^2$ (logarithmic scale), versus $\nu$ and field modulation $\lambda$; the bright ridges are the two van Hove singularities. (b)~Leading instability as a function of the two parameters in (a) at Coulomb strength $\alpha=a_0/a_B=1$, over the range in which the lowest band is separated from the next band by at least $E_0$; dotted lines follow fillings at the VHSs of (a). (c,d)~Leading instability versus $\nu$ and $\alpha$ at $\lambda=-0.20$ and $-0.22$; the dotted lines mark the van Hove filling of the bare band (VHS~2). The color represents the instability scale $\Lambda_c/E_{\mathrm{F}}$ of pairing at zero pair momentum (red) and of charge-density waves (CDW, blue) on a common logarithmic scale. Regions with a pairing instability are labeled by the relative angular momentum $\ell$ of the Cooper pairs under sixfold symmetry, $C_{6z}$. FL denotes the Fermi liquid, which is stable down to $\Lambda=5 \times 10^{-3}W$.}
\label{fig:frg}
\end{figure*}

Figure~\ref{fig:frg}(a) shows the density of states (DOS) at the Fermi level of the lowest band of the bare Hamiltonian, Eq.~\eqref{eq:H0}, as a function of the filling fraction $\nu$ and the magnetic-field modulation strength $\lambda=e  B_0/\hbar g^2$. The DOS is significantly enhanced at the two families of van Hove singularities (VHSs): VHS$_1$, with saddle points at the ``$m$'' points, and VHS$_2$, with saddle points mostly along the $\gamma$--$\kpm$ lines of the Brillouin zone, see Fig.~\ref{fig:bands}.

We now discuss the leading instabilities of the Fermi liquid (FL) in Fig.~\ref{fig:frg}(b) as a function of $\nu$ and $\lambda$ for $\alpha =1$ [Eq.~\eqref{eq:alpha}]. For small magnetic-field modulation strength, $|\lambda| < 0.15$, the band is strongly dispersive ($W\geq3.3E_0$), and the FL remains stable against fluctuations down to $\Lambda_{\mathrm{min}} = 10^{-3}W$, apart from a weak instability at $\Lambda_{\mathrm{c}}\approx1.3\times10^{-3}W$ near the top of the band at $\lambda=-0.14$. As $|\lambda|$ increases, however, the band flattens and the FL develops instabilities, which first occur near the top of the band at large fillings and then move toward smaller fillings. At $\lambda = -0.22$, which corresponds to the narrowest and most strongly correlated band, the FL is unstable at all fillings. At this value of $\lambda$, the dominant instability is a charge-density wave (CDW), which covers $0.175\leq\nu\leq0.9$; at lower filling, $\nu\leq0.15$, it gives way to chiral $\ell=-1$ ($p-ip$) pairing, with the largest pairing scales of the diagram ($\Lambda_c/E_{\mathrm{F}}$ up to $1.1$). Interestingly, away from $\lambda = -0.22$, for $-0.23\leq\lambda\leq-0.18$, the CDW occupies a strip around the van Hove filling, flanked on both sides by $\ell=3$ ($f$-wave) pairing. Pairing in the $f$-wave channel accounts for the vast majority of the pairing instabilities we find in this model.

Figure~\ref{fig:frg}(c,d) shows the leading instability as a function of $\nu$ and $\alpha$ at $\lambda = -0.20$ and $-0.22$, respectively. For small $\alpha$, the Fermi liquid is stable, as expected. Increasing $\alpha$ destabilizes it and leads to Cooper instabilities, predominantly in the $f$-wave pairing channel, except at small filling fractions for $\lambda = -0.22$, where the instability instead occurs in the $\ell = -1$ channel. When $\alpha$ is increased further, Cooper pairing loses to CDW order.

\subsection{Superconducting instabilities are enhanced by quantum geometry}
\label{sec:geometry}
\begin{figure}[t]
\includegraphics[width=\columnwidth]{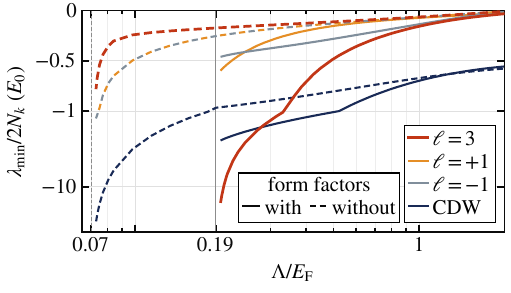}
\caption{RG flow at $\lambda=-0.24$, $\nu=0.35$, $\alpha=1$ with (solid) and without (dashed) the Bloch form factors of the lowest band, versus $\Lambda/E_{\mathrm{F}}$: most attractive eigenvalue $\lambda_{\min}$ of $\Gamma_\Lambda$ in the pairing channels $\ell=3,\pm1$ at zero pair momentum and in the CDW channel. Vertical lines mark $\Lambda_{\mathrm{c}}$. Without the form factors, $\ell=\pm1$ coincide (alternating dashes) and a CDW diverges at $\Lambda_{\mathrm{c}}\approx0.070E_{\mathrm{F}}$; with them, $f$-wave pairing diverges at $\Lambda_{\mathrm{c}}\approx0.19E_{\mathrm{F}}$.}
\label{fig:geometry}
\end{figure}

A natural question is whether the FL instabilities we find are influenced by the quantum geometry of the Chern band. Quantum geometry enters here through the form factors~\cite{Parameswaran2013,Roy2014} in the projected density operator in Eq.~\eqref{eq:density_operator}. Specifically, in the long-wavelength limit, we find
\begin{equation}
    \Lambda_{11}(\mathbf{k},\mathbf{q}) = \exp\!\Big[\,i\,\mathbf{q}\cdot\boldsymbol{\mathcal{A}}(\bar{\mathbf{k}})
  - \frac{q^i q^j}{2}\,g_{ij}(\bar{\mathbf{k}}) + \mathcal{O}(q^3)\Big],
\end{equation}
where $\boldsymbol{\mathcal{A}}$ and $g$ are the Berry connection and the quantum metric of the lowest band, respectively~\cite{Xiao2010,Provost1980}, and $\bar{\mathbf{k}} = \mathbf{k} + \frac{\mathbf{q}}{2}$.

Figure~\ref{fig:geometry} compares the FRG flow of our Chern band at $\lambda=-0.24$, $\nu=0.35$, and $\alpha=1$ with that of a hypothetical band that has exactly the same energies but
$\Lambda_{11}(\mathbf{k},\mathbf{q})\equiv 1$, so that its Berry curvature and quantum metric vanish. Interestingly, quantum geometry enhances the Cooper instability, which then prevails over the charge order that otherwise wins in the model with trivial quantum geometry. Additionally, quantum geometry raises the instability scale, which is a proxy for the critical temperature $T_{\mathrm{c}}$, by a factor of about three.

\begin{figure}[t]
\includegraphics[width=\columnwidth]{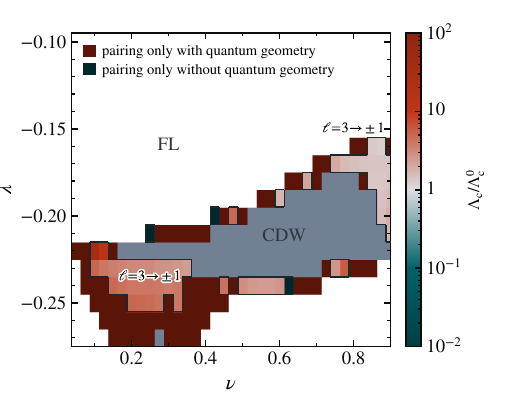}
\caption{Pairing with and without the quantum-geometric form factors at $\alpha=1$, over the parameter range of Fig.~\ref{fig:frg}(b).
The color intensity is the ratio $\Lambda_{\mathrm{c}}/\Lambda^{0}_{\mathrm{c}}$ (logarithmic scale) of the pairing scale of the
Chern band to that of a band with the same energies but with $\Lambda_{11}(\mathbf{k},\mathbf{q})\equiv1$, wherever both bands have a pairing instability at zero pair momentum. $\ell=3\to\pm1$ marks regions where $f$-wave pairing becomes $p$-wave without the form factors.}
\label{fig:pairing_ratio}
\end{figure}

Figure~\ref{fig:pairing_ratio} shows the role of quantum geometry across the phase diagram. While the form factors barely change the CDW instability scale, they strongly affect superconductivity. First, most of the points that are superconducting with the form factors either remain Fermi liquids or become CDWs without them. Second, at those points where superconductivity survives, the critical scale, and hence also the mean-field critical temperature, is suppressed by a factor of about $3$ compared to when the form factors are present. Without the form factors, the pairing at most of these points switches to $p\pm ip$, with $p+ip$ and $p-ip$ degenerate because the band with trivial form factors is time-reversal symmetric. All the points that remain in the $f$-wave channel are nodal and are not topological.

\subsection{Mechanism of superconductivity}
\label{sec:mechanism}
\begin{figure}[t]
\includegraphics[width=\columnwidth]{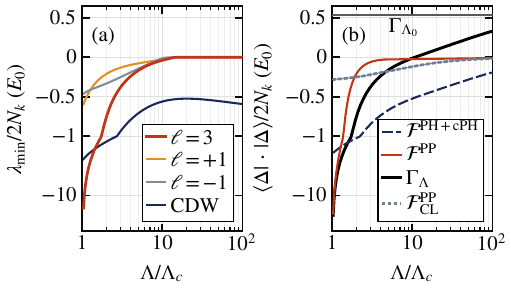}
\caption{RG flow at $\lambda=-0.24$, $\nu=0.35$, $\alpha=1$, at which $f$-wave pairing occurs, versus the infrared cutoff $\Lambda$. (a)~Most attractive eigenvalue $\lambda_{\min}$ of $\Gamma_\Lambda$ in the pairing channels $\ell=3,\pm1$ at zero pair momentum and in the CDW channel (particle-hole, $\mathbf{q}_{\mathrm{D}}\neq0$). (b)~Projections onto the $\ell=3$ gap $\Delta$ that diverges at $\Lambda_{\mathrm{c}}$ ($\sum_{\mathbf{k}}|\Delta_{\mathbf{k}}|^2=1$) of the bare vertex $\Gamma_{\Lambda_0}$, of the Cooper ($\mathcal{F}^{\mathrm{PP}}$) and particle-hole ($\mathcal{F}^{\mathrm{PH+cPH}}$) contributions, of $\Gamma_\Lambda$, and of the Cooper contribution of a flow with the particle-hole channels switched off ($\mathcal{F}^{\mathrm{PP}}_{\mathrm{CL}}$).}
\label{fig:mechanism}
\end{figure}

To shed light on the origin of superconductivity in our model, we track the competing instabilities as functions of the infrared cutoff at a representative $f$-wave point, $\lambda=-0.24$, $\nu=0.35$, and $\alpha=1$ (Fig.~\ref{fig:mechanism}). Figure~\ref{fig:mechanism}(a) shows the most attractive eigenvalue of $\Gamma_{\Lambda}$ in the Cooper channels $\ell=3$ and $\ell=\pm1$ and in the CDW channel. While all channels become attractive below $\Lambda \approx 20 \Lambda_c$, only the $\ell = 3$ pairing instability keeps growing and eventually diverges at $\Lambda_{\mathrm{c}}$.
We now consider the leading $f$-wave superconducting instability of Fig.~\ref{fig:mechanism}(a) and identify the pairing glue.
To this end, Fig.~\ref{fig:mechanism}(b) tracks, as a function of $\Lambda$, the particle-particle contribution $\mathcal{F}^{\mathrm{PP}}$ and the summed particle-hole contribution $\mathcal{F}^{\mathrm{PH}}+\mathcal{F}^{\mathrm{cPH}}$ to the vertex, projected onto the gap $\Delta$ that becomes singular at $\Lambda_{\mathrm{c}}$. Figure~\ref{fig:mechanism}(b) also plots the Cooper contribution $\mathcal{F}^{\mathrm{PP}}_{\mathrm{CL}}$ with the particle-hole feedback switched off. Crucially, the bare interaction, projected onto $\ell = 3$, is repulsive. With particle-hole fluctuations turned off, the Cooper channel renormalizes the repulsion but cannot turn it into an attractive interaction~\cite{MorelAnderson1962}. Initially, the particle-particle contribution remains near zero as the IR cutoff is lowered, while the particle-hole contribution monotonically decreases and hence becomes increasingly attractive. At $\Lambda \approx 11\Lambda_{\mathrm{c}}$, the particle-hole contribution flips the sign of the $\ell = 3$ projection of $\Gamma_{\Lambda}$, and the interaction becomes attractive in the $\ell = 3$ channel. The particle-particle contribution then overtakes the particle-hole contribution at $\Lambda \approx 1.3 \Lambda_{\mathrm{c}}$ and drives the divergence.

\subsection{Mean-field analysis}
\label{sec:topology}
\begin{figure}[t]
\includegraphics[width=\columnwidth]{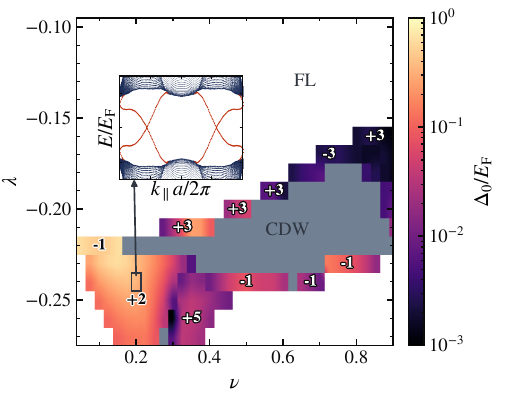}
\caption{Quasiparticle gap $\Delta_0=\min_{\mathbf{k}}E_{\mathbf{k}}$ of the zero-temperature superconductors at $\alpha=1$, with $E_{\mathbf{k}}$ the Bogoliubov quasiparticle energy. The BdG Chern numbers are shown. The gray-colored region is CDW. For clarity, $\Delta_0$ is interpolated between neighboring cells with the same Chern number. Inset: Bogoliubov spectrum of a strip at the point ($\lambda=-0.24$, $\nu=0.2$): bulk states (navy) and chiral Majorana edge branches (red), two per edge, as required by $\mathcal{C}_{\mathrm{BdG}}=+2$.}
\label{fig:qp_gap}
\end{figure}
We now turn to the superconducting states that emerge from the pairing instabilities found by the FRG. Using the mean-field theory of Sec.~\ref{sec:mf}, we determine their topology and estimate their transition temperatures.

Figure~\ref{fig:qp_gap} shows the quasiparticle gap $\Delta_0$ in the pairing regions as a function of the filling fraction $\nu$ and the magnetic-field modulation strength $\lambda$ at $\alpha = 1$. Within each pairing channel, regions with different BdG Chern numbers are separated by lines with vanishing quasiparticle gap. Because $\mathcal{C}_{\mathrm{BdG}}$ is nonzero within each gapped region of Fig.~\ref{fig:qp_gap}, these superconductors are topological. In a strip geometry, each edge carries $|\mathcal{C}_{\mathrm{BdG}}|$ chiral Majorana modes, and a vortex binds an unpaired Majorana zero mode if and only if $\mathcal{C}_{\mathrm{BdG}}$ is odd~\cite{Read2000,Volovik1999,Ivanov2001,Kitaev2006}. Interestingly, at $\lambda \approx -0.24$ and near filling $\nu = 2/3$, the quasiparticle gap is robust ($\Delta_0\approx 0.6$--$1\,T_c$) and $\mathcal{C}_{\mathrm{BdG}} = -1$, consistent with exact-diagonalization and density-matrix renormalization-group (DMRG) studies of models of twisted bilayer MoTe$_2$~\cite{chiralSCFengcheng, ashvin_parker}.

\begin{figure}[t]
\includegraphics[width=\columnwidth]{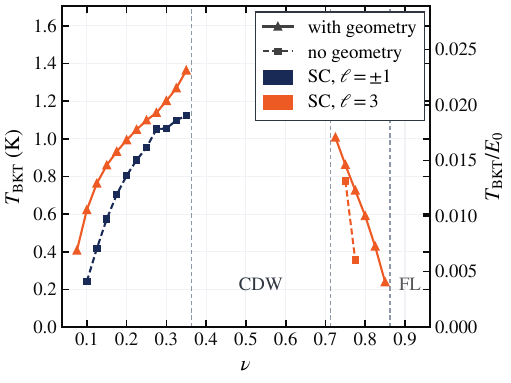}
\caption{Berezinskii--Kosterlitz--Thouless temperature at $\lambda=-0.23$ and $\alpha=1$ for the Chern band with its Bloch form factors (solid lines) and for a band with the same energy eigenvalues but $\Lambda_{11}(\mathbf{k},\mathbf{q})\equiv1$ (dashed lines). $T_{\mathrm{BKT}}$ is calculated from the Kosterlitz RG with the Villain vortex-core energy. Temperatures are expressed in kelvin for $a_0=5$\,nm and $m=0.6m_e$ ($E_0=5.08$\,meV); the right axis gives $T_{\mathrm{BKT}}$ in units of $E_0$.}
\label{fig:tbkt_ff}
\end{figure}

Figure~\ref{fig:tbkt_ff} shows the BKT temperature as a function of filling at $\lambda=-0.23$ and $\alpha=1$, for $a_0=5$\,nm and $m=0.6m_e$. With the Bloch form factors, all superconductors are $f$-wave, and $T_{\mathrm{BKT}}$ reaches about $1.4$\,K. For the band with trivial quantum geometry, the pairing is mostly $p$-wave, with $p+ip$ and $p-ip$ degenerate because this band is time-reversal symmetric. Where pairing develops, the quantum-geometric correction raises $T_{\mathrm{BKT}}$ by a factor of $1.1$--$2.6$.

\section{Concluding Remarks}
\label{sec:conclusion}
We have investigated topological superconductivity in a family of partially filled Chern bands of electrons in a periodic magnetic field with zero net magnetic flux per unit cell. We show that the Fermi liquid becomes unstable and that chiral superconductivity, predominantly in the $f$-wave channel and competing with CDW orders, emerges through particle-hole fluctuations. A mean-field analysis shows that the superconductors are topological. The Bloch form factors, which encode the quantum metric and Berry connection in the long-wavelength limit, play an important role in selecting $f$-wave pairing and typically increase the pairing scale by a factor of about three.

A natural extension of our work is to include the vertex corrections to the superfluid stiffness, which arise from the dependence of the renormalized vertex functions on the center-of-mass momentum of the Cooper pairs. It also remains to be seen whether the superconductors we have found survive in two-loop and multiloop FRG flows~\cite{Eberlein2014,Kugler2018PRL,Kugler2018PRB,Hille2020} and in flows that retain the frequency dependence of the vertex and the self-energy~\cite{Vilardi2019,Vilardi2020}. For strongly correlated Chern bands, where the one-loop FRG is not controlled, DMRG calculations~\cite{Wang2025,WangT2026} and neural-network variational Monte Carlo~\cite{Li2025} offer complementary ways to test whether quantum geometry continues to favor chiral $f$-wave pairing at strong coupling.

\textit{Note added.}---Near the completion of this manuscript, a related FRG-based study of spin- and valley-polarized twisted bilayer MoTe$_2$ appeared~\cite{Klebl2026exchange}, finding $p$- and $f$-wave superconductivity near an incommensurate Kekul\'e bond order. The material-specific model of Ref.~\cite{Klebl2026exchange} complements our minimal model, which allows a systematic analysis of the role of quantum geometry.

\begin{acknowledgments}
\end{acknowledgments}
Work of N.A. and A.B. was supported by the National Science Foundation through the Expand-QISE award NSF-OMA-2329067 and benefited from the resources of Northeastern University's Advanced Scientific Computation Center, the Discovery Cluster, the Massachusetts Technology Collaborative award MTC-22032, and the Quantum Materials and Sensing Institute. We acknowledge the use of Claude Opus 5.5 in assisting with figure creation, automating high-performance computing workflows on the cluster, and data curation.

\vspace{1cm}

\appendix
\section{Single-particle Hamiltonian}
\label{app:H0}
The Hamiltonian of Eq.~\eqref{eq:H0} is
\begin{equation}
H_0=\frac{( \mathbf{p}+e\mathbf{A})^2}{2m},\ \nabla\times \mathbf{A}=2 B_0\sum_{i=1}^{3}\cos\left(\mathbf{G}_i\cdot\mathbf{r}\right)\hat{\mathbf{z}},
\end{equation}

In the Coulomb gauge, $\nabla\cdot\mathbf{A}=0$, it reads
\begin{equation}
    H_0 = \frac{1}{m}\left[-\frac{\hbar^2\boldsymbol{\nabla}^2}{2} - i\hbar e\,\mathbf{A}\cdot \boldsymbol{\nabla}
        + \frac{e^2}{2}\mathbf{A}^2\right],
\end{equation}
with
\begin{equation}
    \mathbf{A} = \frac{2 B_0}{g^2} \sum_{j=1}^3 \hat{\mathbf{z}}\times \mathbf{G}_j \sin\left(\mathbf{G}_j \cdot \mathbf{r}\right).
\end{equation}
We measure lengths in units of $a_0$ and energies in units of $E_0=\hbar^2/ma_0^2$. Using $\lambda=e B_0/\hbar g^2$,
we obtain
\begin{equation}
\begin{split}
    \widetilde{H}\equiv\frac{H_0}{E_0} ={}& -\frac{1}{2}\boldsymbol{\nabla}^2
      - 2i\lambda \sum_{j=1}^3 \sin\left(\mathbf{G}_j\cdot\mathbf{r}\right)\left(\hat{\mathbf{z}}\times\mathbf{G}_j\right)\cdot\boldsymbol{\nabla}\\
      &+ 2\lambda^2 \sum_{j,l=1}^3 \left(\mathbf{G}_j\cdot\mathbf{G}_l\right)\sin\left(\mathbf{G}_j\cdot\mathbf{r}\right)\sin\left(\mathbf{G}_l\cdot\mathbf{r}\right).
\end{split}
\end{equation}
In terms of the six shortest reciprocal lattice vectors, $\mathbf{Q}_{2j-1}=\mathbf{G}_j$ and $\mathbf{Q}_{2j}=-\mathbf{G}_j$
($j=1,2,3$), this becomes
\begin{equation}
    \widetilde{H} = -\frac{1}{2}\boldsymbol{\nabla}^2
    + \sum_{m=1}^{6} e^{i\mathbf{Q}_m\cdot\mathbf{r}}\,\alpha_m(\boldsymbol{\nabla})
    - \frac{\lambda^2}{2}\sum_{n,m=1}^{6}\left(\mathbf{Q}_m\cdot\mathbf{Q}_n\right)e^{i(\mathbf{Q}_m+\mathbf{Q}_n)\cdot\mathbf{r}},
\end{equation}
where $\alpha_j(\boldsymbol{\nabla}) = -\lambda\left(\hat{\mathbf{z}}\times\mathbf{Q}_j\right)\cdot\boldsymbol{\nabla}$. In the plane-wave basis
$\ket{\mathbf{k}+\mathbf{Q}}$, with $\mathbf{k}$ in the Brillouin zone and $\mathbf{Q}$ a reciprocal lattice vector, the
matrix elements are
\begin{equation}
\begin{split}
    \bra{\mathbf{k}+\mathbf{Q}'}\widetilde{H}\ket{\mathbf{k}+\mathbf{Q}}
    ={}& \frac{1}{2}|\mathbf{k}+\mathbf{Q}|^2\delta_{\mathbf{Q}',\mathbf{Q}}\\
    &- i\lambda\sum_{m=1}^{6}\left(\hat{\mathbf{z}}\times\mathbf{Q}_m\right)\cdot\left(\mathbf{k}+\mathbf{Q}\right)\delta_{\mathbf{Q}',\mathbf{Q}+\mathbf{Q}_m}\\
    &- \frac{\lambda^2}{2}\sum_{n,m=1}^{6}\left(\mathbf{Q}_m\cdot\mathbf{Q}_n\right)\delta_{\mathbf{Q}',\mathbf{Q}+\mathbf{Q}_m+\mathbf{Q}_n}.
\end{split}
\end{equation}
To diagonalize this matrix at each $\mathbf{k}$, we keep only the reciprocal lattice vectors satisfying $|\mathbf{Q}|\le Q_{\mathrm{c}}g$. With
$Q_{\mathrm{c}}=5$ (91 plane waves), the bands are converged to within $3\times10^{-5}E_0$.

\section{Self-Energy Calculations}
\label{app:selfenergy}
Here, we review the renormalization of the self-energy for the model in Eq.~\eqref{eq:H0} with interactions projected onto the lowest band. The projected Hamiltonian is expressed as
\begin{equation}
\begin{split}
    \overline{H} ={}& \sum_{\mathbf{k}} \xi_{\mathbf{k}}\mathrm{d}^{\dagger}(\mathbf{k})\mathrm{d}(\mathbf{k})
    + \frac{1}{2 A} \sum_{\mathbf{k}_1, \mathbf{k}_2, \mathbf{q}} v(\mathbf{q}) \Lambda\left(\mathbf{k}_1, \mathbf{q}\right) \Lambda\left(\mathbf{k}_2, -\mathbf{q}\right)\\
    &\times\mathrm{d}^{\dagger}([\mathbf{k}_1 + \mathbf{q}]) \mathrm{d}^{\dagger}([\mathbf{k}_2 - \mathbf{q}]) \mathrm{d}(\mathbf{k}_2)\mathrm{d}(\mathbf{k}_1),
\end{split}
\end{equation}
where $\Lambda(\mathbf{k}, \mathbf{q}) \equiv \langle \psi_{[\mathbf{k}+ \mathbf{q}]}|e^{i\mathbf{q}\cdot \mathbf{r}}|\psi_{\mathbf{k}}\rangle$ are the form factors of the Bloch states $\psi_{\mathbf{k}}\equiv\psi_{1\mathbf{k}}$ in the lowest band, and square brackets denote folding into the first Brillouin zone. We now calculate the translationally invariant Hartree--Fock mean-field Hamiltonian in the normal phase in terms of the momentum-space density $\rho\left(\mathbf{k}\right)\equiv \langle \mathrm{d}^{\dagger}(\mathbf{k})\mathrm{d}(\mathbf{k})\rangle$. Mean-field decoupling of the interaction term leads to
\begin{align}
    \overline{H}_{\mathrm{HF}}
    &= \sum_{\mathbf{k}} \xi_{\mathbf{k}}
    \mathrm{d}^{\dagger}(\mathbf{k})\mathrm{d}(\mathbf{k})
    + \frac{1}{A}\sum_{\mathbf{k}, \mathbf{k}', \mathbf{Q}}
    v(\mathbf{Q}) \Lambda\left(\mathbf{k}, \mathbf{Q}\right)
    \nonumber \\
    &\quad\times\Lambda\left(\mathbf{k}', -\mathbf{Q}\right)
    \rho(\mathbf{k}') \mathrm{d}^{\dagger}(\mathbf{k})\mathrm{d}(\mathbf{k})
    \nonumber \\
    &\quad - \frac{1}{A}\sum_{\mathbf{k}, \mathbf{k}', \mathbf{Q}}
    v\left(\mathbf{k}'-\mathbf{k}+\mathbf{Q}\right)
    \Lambda\left(\mathbf{k}, \mathbf{k}'-\mathbf{k}+\mathbf{Q}\right)
    \nonumber \\
    &\quad\times\Lambda\left(\mathbf{k}', -\mathbf{k}'+\mathbf{k}-\mathbf{Q}\right)
    \rho\left(\mathbf{k}'\right)
    \mathrm{d}^{\dagger}(\mathbf{k})\mathrm{d}(\mathbf{k}).
\end{align}
Here, an additive constant has been omitted, and $\mathbf{Q}$ runs over the reciprocal lattice vectors. The second and third terms are the Hartree and Fock contributions to the mean-field Hamiltonian. We now define the Hartree and Fock self-energies, $\Sigma^{\mathrm{H}}(\mathbf{k})$ and $\Sigma^{\mathrm{F}}({\mathbf{k}})$, by
\begin{align}
    \Sigma^{\mathrm{H}}(\mathbf{k}) &\equiv \frac{1}{A}\sum_{\mathbf{k}', \mathbf{Q}}
    v(\mathbf{Q}) \Lambda\left(\mathbf{k}, \mathbf{Q}\right)
    \Lambda\left(\mathbf{k}', -\mathbf{Q}\right)
    \rho(\mathbf{k}'), \\
    \Sigma^{\mathrm{F}}(\mathbf{k}) &\equiv - \frac{1}{A}\sum_{\mathbf{k}', \mathbf{Q}}
    v\left(\mathbf{k}'-\mathbf{k}+\mathbf{Q}\right)
    \Lambda\left(\mathbf{k}, \mathbf{k}'-\mathbf{k}+\mathbf{Q}\right)
    \nonumber \\
    &\quad\times\Lambda\left(\mathbf{k}', -\mathbf{k}'+\mathbf{k}-\mathbf{Q}\right)
    \rho\left(\mathbf{k}'\right),
\end{align}
and so the mean-field Hamiltonian reads
\begin{equation}
    \overline{H}_{\mathrm{HF}} = \sum_{\mathbf{k}} \left[\xi_{\mathbf{k}}+ \Sigma^{\mathrm{H}}(\mathbf{k})+ \Sigma^{\mathrm{F}}(\mathbf{k})\right]\mathrm{d}^{\dagger}(\mathbf{k})\mathrm{d}(\mathbf{k}).
\end{equation}
At the beginning of the RG flow, the self-energy is initialized to first order in the interaction using the UV equal-time contraction $\rho_0^{>}(\mathbf{k})$ associated with Matsubara frequencies $|\omega|>\Lambda_0$. The zero-temperature bare Euclidean Green's function is decomposed into UV and IR contributions, $\mathrm{G}_0(\tau,\mathbf{k})=\mathrm{G}_0^{>}(\tau,\mathbf{k})+\mathrm{G}_0^{<}(\tau,\mathbf{k})$, with
\begin{align}
    \mathrm{G}_0^{>}(\tau,\mathbf{k})
    &\equiv \int_{|\omega|>\Lambda_0}\frac{d\omega}{2\pi}\,
    \frac{e^{i\omega\tau}}{i\omega-\xi_{\mathbf{k}}}, \\
    \mathrm{G}_0^{<}(\tau,\mathbf{k})
    &\equiv \int_{|\omega|<\Lambda_0}\frac{d\omega}{2\pi}\,
    \frac{e^{i\omega\tau}}{i\omega-\xi_{\mathbf{k}}}.
\end{align}
The UV equal-time contraction is therefore
\begin{equation}
    \rho_0^{>}(\mathbf{k})
    \equiv \lim_{\tau\rightarrow0^+}\mathrm{G}_0^{>}(\tau,\mathbf{k})
    =\frac{1}{2}-\frac{1}{\pi}\arctan\!\left(\frac{\xi_{\mathbf{k}}}{\Lambda_0}\right),
\end{equation}
where the equal-time limit is taken after the frequency integration.

Next, we investigate the corrections to the self-energy under the RG flow. Our approach uses a sharp frequency cutoff at zero temperature, a static vertex, and a real, frequency-independent self-energy. Consider reducing the IR cutoff energy from $\Lambda$ to $\Lambda - \delta \Lambda$, with $\delta\Lambda>0$. In this process, the self-energy changes to
\begin{equation}\label{eq:Sigma_diff_RG_flow}
    \Sigma_{\Lambda - \delta \Lambda}(\mathbf{k}) = \Sigma_{\Lambda}(\mathbf{k}) + \frac{1}{N_{\mathrm{s}}}\sum_{\mathbf{p}} \Gamma_{\Lambda}\left(\mathbf{k}, \mathbf{p}, \mathbf{k}, \mathbf{p}\right) \delta \rho_{\Lambda}\left(\mathbf{p}\right) + \mathcal{O}\!\left(\delta\Lambda^2\right),
\end{equation}
where
\begin{equation}\label{eq:def_delta_rho_shell_integr}
\begin{split}
    \delta\rho_{\Lambda}(\mathbf{p}) &\equiv \int_{\Lambda-\delta\Lambda<|\omega|<\Lambda}\frac{d\omega}{2\pi}\,\frac{1}{i\omega-\xi_{\mathbf{p}}-\Sigma_{\Lambda}(\mathbf{p})}\\
    &= -\frac{\delta\Lambda}{\pi}\frac{\xi_{\mathbf{p}}+\Sigma_{\Lambda}(\mathbf{p})}{\Lambda^2+\left[\xi_{\mathbf{p}}+\Sigma_{\Lambda}(\mathbf{p})\right]^2}+\mathcal{O}\!\left(\delta\Lambda^2\right)
\end{split}
\end{equation}
is the equal-time contraction over Matsubara frequencies within the shell $\Lambda - \delta \Lambda < |\omega| < \Lambda$, with $\Sigma_\Lambda$ held fixed. From Eqs.~\eqref{eq:Sigma_diff_RG_flow} and~\eqref{eq:def_delta_rho_shell_integr}, we find the RG flow equation for the self-energy~\cite{Metzner2012},
\begin{equation}
    \frac{d\Sigma_{\Lambda}(\mathbf{k})}{d\Lambda}
    = \frac{1}{\pi N_s}\sum_{\mathbf{p}}
    \Gamma_{\Lambda}(\mathbf{k},\mathbf{p},\mathbf{k},\mathbf{p})
    \frac{\xi_{\mathbf{p}}+\Sigma_{\Lambda}(\mathbf{p})}
    {\Lambda^2+\left[\xi_{\mathbf{p}}+\Sigma_{\Lambda}(\mathbf{p})\right]^2}.
\end{equation}

\bibliography{main}

@article{Cai2023,
  author = {Cai, J. and Anderson, E. and Wang, C. and Zhang, X. and Liu, X. and Holtzmann, W. and Zhang, Y. and Fan, F. and Taniguchi, T. and Watanabe, K. and others},
  title = {{Signatures of fractional quantum anomalous Hall states in twisted MoTe$_2$}},
  journal = {Nature},
  volume = {622},
  year = {2023},
  pages = {63},
  doi = {10.1038/s41586-023-06289-w}
}

@article{Zeng2023,
  author = {Zeng, Y. and Xia, Z. and Kang, K. and Zhu, J. and Kn{\"u}ppel, P. and Vaswani, C. and Watanabe, K. and Taniguchi, T. and Mak, K. F. and Shan, J.},
  title = {{Thermodynamic evidence of fractional Chern insulator in moir\'e MoTe$_2$}},
  journal = {Nature},
  volume = {622},
  year = {2023},
  pages = {69},
  doi = {10.1038/s41586-023-06452-3}
}

@article{Park2023,
  author = {Park, H. and Cai, J. and Anderson, E. and Zhang, Y. and Zhu, J. and Liu, X. and Wang, C. and Holtzmann, W. and Hu, C. and Liu, Z. and others},
  title = {{Observation of fractionally quantized anomalous Hall effect}},
  journal = {Nature},
  volume = {622},
  year = {2023},
  pages = {74},
  doi = {10.1038/s41586-023-06536-0}
}

@article{Xu2023,
  author = {Xu, F. and Sun, Z. and Jia, T. and Liu, C. and Xu, C. and Li, C. and Gu, Y. and Watanabe, K. and Taniguchi, T. and Tong, B. and others},
  title = {{Observation of integer and fractional quantum anomalous Hall effects in twisted bilayer MoTe$_2$}},
  journal = {Phys. Rev. X},
  volume = {13},
  year = {2023},
  pages = {031037},
  doi = {10.1103/PhysRevX.13.031037}
}

@article{Lu2024,
  author = {Lu, Z. and Han, T. and Yao, Y. and Reddy, A. P. and Yang, J. and Seo, J. and Watanabe, K. and Taniguchi, T. and Fu, L. and Ju, L.},
  title = {{Fractional quantum anomalous Hall effect in multilayer graphene}},
  journal = {Nature},
  volume = {626},
  year = {2024},
  pages = {759},
  doi = {10.1038/s41586-023-07010-7}
}

@article{Read2000,
  author = {Read, N. and Green, D.},
  title = {{Paired states of fermions in two dimensions with breaking of parity and time-reversal symmetries and the fractional quantum Hall effect}},
  journal = {Phys. Rev. B},
  volume = {61},
  year = {2000},
  pages = {10267},
  doi = {10.1103/PhysRevB.61.10267}
}

@article{Kallin2016,
  author = {Kallin, C. and Berlinsky, J.},
  title = {{Chiral superconductors}},
  journal = {Rep. Prog. Phys.},
  volume = {79},
  year = {2016},
  pages = {054502},
  doi = {10.1088/0034-4885/79/5/054502}
}

@article{Kohn1965,
  author = {Kohn, W. and Luttinger, J. M.},
  title = {{New mechanism for superconductivity}},
  journal = {Phys. Rev. Lett.},
  volume = {15},
  year = {1965},
  pages = {524},
  doi = {10.1103/PhysRevLett.15.524}
}

@article{Chubukov1993,
  author = {Chubukov, A. V.},
  title = {{Kohn-Luttinger effect and the instability of a two-dimensional repulsive Fermi liquid at $T=0$}},
  journal = {Phys. Rev. B},
  volume = {48},
  year = {1993},
  pages = {1097},
  doi = {10.1103/PhysRevB.48.1097}
}

@article{Raghu2010,
  author = {Raghu, S. and Kivelson, S. A. and Scalapino, D. J.},
  title = {{Superconductivity in the repulsive Hubbard model: An asymptotically exact weak-coupling solution}},
  journal = {Phys. Rev. B},
  volume = {81},
  year = {2010},
  pages = {224505},
  doi = {10.1103/PhysRevB.81.224505}
}

@article{Isobe2018,
  author = {Isobe, H. and Yuan, N. F. Q. and Fu, L.},
  title = {{Unconventional superconductivity and density waves in twisted bilayer graphene}},
  journal = {Phys. Rev. X},
  volume = {8},
  year = {2018},
  pages = {041041},
  doi = {10.1103/PhysRevX.8.041041}
}

@article{Kennes2018,
  author = {Kennes, D. M. and Lischner, J. and Karrasch, C.},
  title = {{Strong correlations and $d+id$ superconductivity in twisted bilayer graphene}},
  journal = {Phys. Rev. B},
  volume = {98},
  year = {2018},
  pages = {241407(R)},
  doi = {10.1103/PhysRevB.98.241407}
}

@article{Gonzalez2019,
  author = {Gonz{\'a}lez, J. and Stauber, T.},
  title = {{Kohn-Luttinger superconductivity in twisted bilayer graphene}},
  journal = {Phys. Rev. Lett.},
  volume = {122},
  year = {2019},
  pages = {026801},
  doi = {10.1103/PhysRevLett.122.026801}
}

@article{Chatterjee2022,
  author = {Chatterjee, S. and Wang, T. and Berg, E. and Zaletel, M. P.},
  title = {{Inter-valley coherent order and isospin fluctuation mediated superconductivity in rhombohedral trilayer graphene}},
  journal = {Nat. Commun.},
  volume = {13},
  year = {2022},
  pages = {6013},
  doi = {10.1038/s41467-022-33561-w}
}

@article{Cea2022,
  author = {Cea, T. and Pantale{\'o}n, P. A. and Phong, V. T. and Guinea, F.},
  title = {{Superconductivity from repulsive interactions in rhombohedral trilayer graphene: A Kohn-Luttinger-like mechanism}},
  journal = {Phys. Rev. B},
  volume = {105},
  year = {2022},
  pages = {075432},
  doi = {10.1103/PhysRevB.105.075432}
}

@article{Geier2026,
  author = {Geier, M. and Davydova, M. and Fu, L.},
  title = {{Chiral and topological superconductivity in isospin polarized multilayer graphene}},
  journal = {Nat. Commun.},
  volume = {17},
  year = {2026},
  pages = {232},
  doi = {10.1038/s41467-025-66902-6}
}

@article{Ghazaryan2021,
  author = {Ghazaryan, A. and Holder, T. and Serbyn, M. and Berg, E.},
  title = {{Unconventional superconductivity in systems with annular Fermi surfaces: Application to rhombohedral trilayer graphene}},
  journal = {Phys. Rev. Lett.},
  volume = {127},
  year = {2021},
  pages = {247001},
  doi = {10.1103/PhysRevLett.127.247001}
}

@article{Chou2024,
  author = {Chou, Y.-Z. and Zhu, J. and {Das Sarma}, S.},
  title = {{Intravalley spin-polarized superconductivity in rhombohedral tetralayer graphene}},
  journal = {Phys. Rev. B},
  volume = {111},
  year = {2025},
  pages = {174523},
  doi = {10.1103/PhysRevB.111.174523}
}

@article{Xu2025,
  author = {Xu, C. and Zou, N. and Peshcherenko, N. and Jahin, A. and Li, T. and Lin, S.-Z. and Zhang, Y.},
  title = {{Chiral superconductivity from spin polarized Chern band in twisted MoTe$_2$}},
  journal = {Phys. Rev. Lett.},
  volume = {135},
  year = {2025},
  pages = {266005},
  doi = {10.1103/h22z-4hsj}
}

@misc{Zou2026,
  author = {Zou, N. and Xu, C. and Barlas, Y. and Zhang, Y.},
  title = {{Kohn--Luttinger superconductivity in flat Chern bands}},
  eprint = {2606.17205},
  archivePrefix = {arXiv},
  year = {2026}
}

@article{Jahin2026,
  author = {Jahin, A. and Lin, S.-Z.},
  title = {{Enhanced Kohn-Luttinger superconductivity in geometric bands}},
  journal = {Phys. Rev. B},
  volume = {113},
  year = {2026},
  pages = {014504},
  doi = {10.1103/gt8h-czf3}
}

@article{Shavit2025,
  author = {Shavit, G. and Alicea, J.},
  title = {{Quantum geometric Kohn-Luttinger superconductivity}},
  journal = {Phys. Rev. Lett.},
  volume = {134},
  year = {2025},
  pages = {176001},
  doi = {10.1103/PhysRevLett.134.176001}
}

@misc{Fonseca2026,
  author = {Fonseca, A. G. and Reddy, A. P. and Abouelkomsan, A. and Fu, L. and Solja{\v{c}}i{\'c}, M.},
  title = {{Zoology of chiral superconductors in Chern bands}},
  eprint = {2609.31839},
  archivePrefix = {arXiv},
  year = {2026}
}

@misc{Dong2025,
  author = {Dong, Z. and Lee, P. A.},
  title = {{A controlled expansion for pairing in a polarized band with strong repulsion}},
  eprint = {2503.11079},
  archivePrefix = {arXiv},
  year = {2025}
}

@article{Tavakol2026,
  author = {Tavakol, O. and Scaffidi, T.},
  title = {{Pairing around a single Dirac point: A unifying view of Kohn-Luttinger superconductivity in Chern bands, quarter metals, and topological surface states}},
  journal = {Phys. Rev. B},
  volume = {113},
  year = {2026},
  pages = {144502},
  doi = {10.1103/1tg5-qhtf}
}

@article{Metzner2012,
  author = {Metzner, W. and Salmhofer, M. and Honerkamp, C. and Meden, V. and Sch{\"o}nhammer, K.},
  title = {{Functional renormalization group approach to correlated fermion systems}},
  journal = {Rev. Mod. Phys.},
  volume = {84},
  year = {2012},
  pages = {299},
  doi = {10.1103/RevModPhys.84.299}
}

@article{Husemann2009,
  author = {Husemann, C. and Salmhofer, M.},
  title = {{Efficient parametrization of the vertex function, $\Omega$ scheme, and the $t,t'$ Hubbard model at van Hove filling}},
  journal = {Phys. Rev. B},
  volume = {79},
  year = {2009},
  pages = {195125},
  doi = {10.1103/PhysRevB.79.195125}
}

@article{Fischer2025,
  author = {Fischer, A. and Klebl, L. and Cr{\'e}pel, V. and Ryee, S. and Rubio, A. and Xian, L. and Wehling, T. O. and Georges, A. and Kennes, D. M. and Millis, A. J.},
  title = {{Theory of intervalley-coherent AFM order and topological superconductivity in tWSe$_2$}},
  journal = {Phys. Rev. X},
  volume = {15},
  year = {2025},
  pages = {041055},
  doi = {10.1103/gfzx-rrcr}
}

@article{Tahir2020,
  author = {Tahir, M. and Pinaud, O. and Chen, H.},
  title = {{Emergent flat band lattices in spatially periodic magnetic fields}},
  journal = {Phys. Rev. B},
  volume = {102},
  year = {2020},
  pages = {035425},
  doi = {10.1103/PhysRevB.102.035425}
}

@article{Paul2023,
  author = {Paul, N. and Zhang, Y. and Fu, L.},
  title = {{Giant proximity exchange and flat Chern band in 2D magnet-semiconductor heterostructures}},
  journal = {Sci. Adv.},
  volume = {9},
  year = {2023},
  pages = {eabn1401},
  doi = {10.1126/sciadv.abn1401}
}

@misc{Abouelkomsan2025,
  author = {Abouelkomsan, A. and Geier, M. and Fu, L.},
  title = {{Topological order in neural wavefunctions}},
  eprint = {2512.01863},
  archivePrefix = {arXiv},
  year = {2025}
}

@article{Wu2019,
  author = {Wu, F. and Lovorn, T. and Tutuc, E. and Martin, I. and MacDonald, A. H.},
  title = {{Topological insulators in twisted transition metal dichalcogenide homobilayers}},
  journal = {Phys. Rev. Lett.},
  volume = {122},
  year = {2019},
  pages = {086402},
  doi = {10.1103/PhysRevLett.122.086402}
}

@article{Morales2024,
  author = {Morales-Dur{\'a}n, N. and Wei, N. and Shi, J. and MacDonald, A. H.},
  title = {{Magic angles and fractional Chern insulators in twisted homobilayer transition metal dichalcogenides}},
  journal = {Phys. Rev. Lett.},
  volume = {132},
  year = {2024},
  pages = {096602},
  doi = {10.1103/PhysRevLett.132.096602}
}

@article{Shi2024,
  author = {Shi, J. and Morales-Dur{\'a}n, N. and Khalaf, E. and MacDonald, A. H.},
  title = {{Adiabatic approximation and Aharonov-Casher bands in twisted homobilayer transition metal dichalcogenides}},
  journal = {Phys. Rev. B},
  volume = {110},
  year = {2024},
  pages = {035130},
  doi = {10.1103/PhysRevB.110.035130}
}

@article{Xiao2010,
  author = {Xiao, D. and Chang, M.-C. and Niu, Q.},
  title = {{Berry phase effects on electronic properties}},
  journal = {Rev. Mod. Phys.},
  volume = {82},
  year = {2010},
  pages = {1959},
  doi = {10.1103/RevModPhys.82.1959}
}

@article{Xia2025,
  author = {Xia, Y. and Han, Z. and Watanabe, K. and Taniguchi, T. and Shan, J. and Mak, K. F.},
  title = {{Superconductivity in twisted bilayer WSe$_2$}},
  journal = {Nature},
  volume = {637},
  year = {2025},
  pages = {833},
  doi = {10.1038/s41586-024-08116-2}
}

@article{Guo2025,
  author = {Guo, Y. and Pack, J. and Swann, J. and Holtzman, L. and Cothrine, M. and Watanabe, K. and Taniguchi, T. and Mandrus, D. G. and Barmak, K. and Hone, J. and Millis, A. J. and Pasupathy, A. and Dean, C. R.},
  title = {{Superconductivity in 5.0$^\circ$ twisted bilayer WSe$_2$}},
  journal = {Nature},
  volume = {637},
  year = {2025},
  pages = {839},
  doi = {10.1038/s41586-024-08381-1}
}

@article{Schrade2024,
  author = {Schrade, C. and Fu, L.},
  title = {{Nematic, chiral, and topological superconductivity in twisted transition metal dichalcogenides}},
  journal = {Phys. Rev. B},
  volume = {110},
  year = {2024},
  pages = {035143},
  doi = {10.1103/PhysRevB.110.035143}
}

@article{Qin2025,
  author = {Qin, W. and Qiu, W.-X. and Wu, F.},
  title = {{Topological chiral superconductivity mediated by intervalley antiferromagnetic fluctuations in twisted bilayer WSe$_2$}},
  journal = {Phys. Rev. Lett.},
  volume = {135},
  year = {2025},
  pages = {246002},
  doi = {10.1103/kf2b-r9g5}
}

@misc{XuF2025,
  author = {Xu, F. and Sun, Z. and Li, J. and Zheng, C. and Xu, C. and Gao, J. and Jia, T. and Su, Y. and Watanabe, K. and Taniguchi, T. and Tong, B. and Lu, L. and Jia, J. and Shi, Z. and Jiang, S. and Lin, J. and Zhang, Y. and Zhang, Y. and Lei, S. and Liu, X. and Li, T.},
  title = {{Signatures of unconventional superconductivity near reentrant and fractional quantum anomalous Hall insulators}},
  eprint = {2504.06972},
  archivePrefix = {arXiv},
  year = {2025}
}

@article{Guerci2025,
  author = {Guerci, D. and Abouelkomsan, A. and Fu, L.},
  title = {{From fractionalization to chiral topological superconductivity in a flat Chern band}},
  journal = {Phys. Rev. Lett.},
  volume = {135},
  year = {2025},
  pages = {186601},
  doi = {10.1103/zm39-dstj}
}

@misc{Wang2025,
  author = {Wang, T. and Zaletel, M. P.},
  title = {{Chiral superconductivity near a fractional Chern insulator}},
  eprint = {2507.07921},
  archivePrefix = {arXiv},
  year = {2025}
}

@article{Reiss2007,
  author = {Reiss, J. and Rohe, D. and Metzner, W.},
  title = {{Renormalized mean-field analysis of antiferromagnetism and $d$-wave superconductivity in the two-dimensional Hubbard model}},
  journal = {Phys. Rev. B},
  volume = {75},
  year = {2007},
  pages = {075110},
  doi = {10.1103/PhysRevB.75.075110}
}

@article{Wang2014,
  author = {Wang, J. and Eberlein, A. and Metzner, W.},
  title = {{Competing order in correlated electron systems made simple: Consistent fusion of functional renormalization and mean-field theory}},
  journal = {Phys. Rev. B},
  volume = {89},
  year = {2014},
  pages = {121116},
  doi = {10.1103/PhysRevB.89.121116}
}

@article{Nelson1977,
  author = {Nelson, D. R. and Kosterlitz, J. M.},
  title = {{Universal jump in the superfluid density of two-dimensional superfluids}},
  journal = {Phys. Rev. Lett.},
  volume = {39},
  year = {1977},
  pages = {1201},
  doi = {10.1103/PhysRevLett.39.1201}
}

@article{Kosterlitz1974,
  author = {Kosterlitz, J. M.},
  title = {{The critical properties of the two-dimensional xy model}},
  journal = {J. Phys. C: Solid State Phys.},
  volume = {7},
  year = {1974},
  pages = {1046},
  doi = {10.1088/0022-3719/7/6/005}
}

@article{Peotta2015,
  author = {Peotta, S. and T{\"o}rm{\"a}, P.},
  title = {{Superfluidity in topologically nontrivial flat bands}},
  journal = {Nat. Commun.},
  volume = {6},
  year = {2015},
  pages = {8944},
  doi = {10.1038/ncomms9944}
}

@article{Vilardi2020,
  author = {Vilardi, D. and Bonetti, P. M. and Metzner, W.},
  title = {{Dynamical functional renormalization group computation of order parameters and critical temperatures in the two-dimensional Hubbard model}},
  journal = {Phys. Rev. B},
  volume = {102},
  year = {2020},
  pages = {245128},
  doi = {10.1103/PhysRevB.102.245128}
}

@article{Zhou2022BBG,
  author  = {Zhou, Haoxin and Holleis, Ludwig and Saito, Yu and Cohen, Liam A. and Huynh, William and Patterson, Caitlin L. and Yang, Fangyuan and Taniguchi, Takashi and Watanabe, Kenji and Young, Andrea F.},
  title   = {Isospin magnetism and spin-polarized superconductivity in {Bernal} bilayer graphene},
  journal = {Science},
  volume  = {375},
  number  = {6582},
  pages   = {774--778},
  year    = {2022},
  doi     = {10.1126/science.abm8386}
}

@article{Zhang2023BBG,
  author  = {Zhang, Yiran and Polski, Robert and Thomson, Alex and Lantagne-Hurtubise, {\'E}tienne and Lewandowski, Cyprian and Zhou, Haoxin and Watanabe, Kenji and Taniguchi, Takashi and Alicea, Jason and Nadj-Perge, Stevan},
  title   = {Enhanced superconductivity in spin--orbit proximitized bilayer graphene},
  journal = {Nature},
  volume  = {613},
  number  = {7943},
  pages   = {268--273},
  year    = {2023},
  doi     = {10.1038/s41586-022-05446-x}
}

@article{Li2024BBG,
  author  = {Li, Chushan and Xu, Fan and Li, Bohao and Li, Jiayi and Li, Guoan and Watanabe, Kenji and Taniguchi, Takashi and Tong, Bingbing and Shen, Jie and Lu, Li and Jia, Jinfeng and Wu, Fengcheng and Liu, Xiaoxue and Li, Tingxin},
  title   = {Tunable superconductivity in electron- and hole-doped {Bernal} bilayer graphene},
  journal = {Nature},
  volume  = {631},
  number  = {8020},
  pages   = {300--306},
  year    = {2024},
  doi     = {10.1038/s41586-024-07584-w}
}

@article{Holleis2025BBG,
  author  = {Holleis, Ludwig and Patterson, Caitlin L. and Zhang, Yiran and Vituri, Yaar and Yoo, Heun Mo and Zhou, Haoxin and Taniguchi, Takashi and Watanabe, Kenji and Berg, Erez and Nadj-Perge, Stevan and Young, Andrea F.},
  title   = {Nematicity and orbital depairing in superconducting {Bernal} bilayer graphene},
  journal = {Nature Physics},
  volume  = {21},
  pages   = {444--450},
  year    = {2025},
  doi     = {10.1038/s41567-024-02776-7}
}

@article{Chen2019ABCmoire,
  author  = {Chen, Guorui and Sharpe, Aaron L. and Gallagher, Patrick and Rosen, Ilan T. and Fox, Eli J. and Jiang, Lili and Lyu, Bosai and Li, Hongyuan and Watanabe, Kenji and Taniguchi, Takashi and Jung, Jeil and Shi, Zhiwen and Goldhaber-Gordon, David and Zhang, Yuanbo and Wang, Feng},
  title   = {Signatures of tunable superconductivity in a trilayer graphene moir{\'e} superlattice},
  journal = {Nature},
  volume  = {572},
  number  = {7768},
  pages   = {215--219},
  year    = {2019},
  doi     = {10.1038/s41586-019-1393-y}
}

@article{Zhou2021RTG,
  author  = {Zhou, Haoxin and Xie, Tian and Taniguchi, Takashi and Watanabe, Kenji and Young, Andrea F.},
  title   = {Superconductivity in rhombohedral trilayer graphene},
  journal = {Nature},
  volume  = {598},
  number  = {7881},
  pages   = {434--438},
  year    = {2021},
  doi     = {10.1038/s41586-021-03926-0}
}

@article{Choi2025R4G,
  author  = {Choi, Youngjoon and Choi, Ysun and Valentini, Marco and Patterson, Caitlin L. and Holleis, Ludwig F. W. and Sheekey, Owen I. and Stoyanov, Hari and Cheng, Xiang and Taniguchi, Takashi and Watanabe, Kenji and Young, Andrea F.},
  title   = {Superconductivity and quantized anomalous {Hall} effect in rhombohedral graphene},
  journal = {Nature},
  volume  = {639},
  number  = {8054},
  pages   = {342--347},
  year    = {2025},
  doi     = {10.1038/s41586-025-08621-y}
}

@article{Han2025chiral,
  author  = {Han, Tonghang and Lu, Zhengguang and Hadjri, Zach and Shi, Lihan and Wu, Zhenghan and Xu, Wei and Yao, Yuxuan and Cotten, Armel A. and Sharifi Sedeh, Omid and Weldeyesus, Henok and Yang, Jixiang and Seo, Junseok and Ye, Shenyong and Zhou, Muyang and Liu, Haoyang and Shi, Gang and Hua, Zhenqi and Watanabe, Kenji and Taniguchi, Takashi and Xiong, Peng and Zumb{\"u}hl, Dominik M. and Fu, Liang and Ju, Long},
  title   = {Signatures of chiral superconductivity in rhombohedral graphene},
  journal = {Nature},
  volume  = {643},
  number  = {8072},
  pages   = {654--661},
  year    = {2025},
  doi     = {10.1038/s41586-025-09169-7}
}

@article{Seo2026family,
  author  = {Seo, Junseok and Cotten, Armel A. and Ye, Shenyong and Xu, Mingchi and Sharifi Sedeh, Omid and Weldeyesus, Henok and Han, Tonghang and Lu, Zhengguang and Wu, Zhenghan and Xu, Wei and Yang, Jixiang and Aitken, Emily and Liong, Prayoga P. and Pattanakanvijit, Phatthanon and Hadjri, Zach and Gazizulin, Rasul and Watanabe, Kenji and Taniguchi, Takashi and Li, Mingda and Zumb{\"u}hl, Dominik M. and Ju, Long},
  title   = {Family of magnetic field-boosted superconductors in rhombohedral graphene},
  journal = {Nature},
  volume  = {656},
  number  = {8126},
  pages   = {60--66},
  year    = {2026},
  doi     = {10.1038/s41586-026-10815-x}
}

@article{Xie2026PRL,
  author  = {Xie, Jian and Huo, Zihao and Chen, Zhimou and Zhang, Zaizhe and Watanabe, Kenji and Taniguchi, Takashi and Lin, Xi and Lu, Xiaobo},
  title   = {Magnetic-field-driven insulator-superconductor transition in rhombohedral graphene},
  journal = {Physical Review Letters},
  volume  = {136},
  pages   = {176505},
  year    = {2026},
  doi     = {10.1103/clmb-jmyd}
}

@article{Zheng2026R7G,
  author  = {Zheng, Chuanqi and Li, Chushan and Zhang, Chenyu and Watanabe, Kenji and Taniguchi, Takashi and Yang, Hao and Guan, Dandan and Liu, Liang and Wang, Shiyong and Li, Yaoyi and Zheng, Hao and Liu, Canhua and Jia, Jinfeng and Shi, Zhiwen and Chen, Guorui and Li, Tingxin and Liu, Xiaoxue},
  title   = {Multiple superconducting phases in rhombohedral heptalayer graphene},
  journal = {Chinese Physics Letters},
  volume  = {43},
  number  = {6},
  pages   = {060718},
  year    = {2026},
  doi     = {10.1088/0256-307X/43/6/060718}
}

@article{Gil2026,
  author = {Gil, A. and Berg, E.},
  title = {{Charge and pair density waves in a spin- and valley-polarized system at a Van Hove singularity}},
  journal = {Phys. Rev. B},
  volume = {113},
  pages = {075154},
  year = {2026},
  doi = {10.1103/b39r-bjxs}
}

@misc{Murshed2026,
  author = {Murshed, S. A. and Roy, B.},
  title = {{Pair-density-wave in quarter-metals from a repulsive fermionic interaction in graphene heterostructures: A renormalization group study}},
  eprint = {2512.10944},
  archivePrefix = {arXiv},
  year = {2025}
}

@misc{Zhao2026,
  author = {Zhao, J.-Y. and Chou, Y.-Z. and Das Sarma, S.},
  title = {{Emergent attraction and competing orders near the Van Hove singularity in rhombohedral $n$-layer graphene}},
  eprint = {2611.23232},
  archivePrefix = {arXiv},
  year = {2026}
}

@article{Berezinskii1971,
  author = {Berezinskii, V. L.},
  title = {{Destruction of long-range order in one-dimensional and two-dimensional systems having a continuous symmetry group I. Classical systems}},
  journal = {Sov. Phys. JETP},
  volume = {32},
  pages = {493},
  year = {1971}
}

@article{Berezinskii1972,
  author = {Berezinskii, V. L.},
  title = {{Destruction of long-range order in one-dimensional and two-dimensional systems possessing a continuous symmetry group. II. Quantum systems}},
  journal = {Sov. Phys. JETP},
  volume = {34},
  pages = {610},
  year = {1972}
}

@article{KosterlitzThouless1973,
  author = {Kosterlitz, J. M. and Thouless, D. J.},
  title = {{Ordering, metastability and phase transitions in two-dimensional systems}},
  journal = {J. Phys. C: Solid State Phys.},
  volume = {6},
  pages = {1181},
  year = {1973}
}

@article{Villain1975,
  author = {Villain, J.},
  title = {{Theory of one- and two-dimensional magnets with an easy magnetization plane. II. The planar, classical, two-dimensional magnet}},
  journal = {J. Phys. (Paris)},
  volume = {36},
  pages = {581},
  year = {1975}
}

@article{Liang2017,
  author = {Liang, L. and Vanhala, T. I. and Peotta, S. and Siro, T. and Harju, A. and T{\"o}rm{\"a}, P.},
  title = {{Band geometry, Berry curvature, and superfluid weight}},
  journal = {Phys. Rev. B},
  volume = {95},
  pages = {024515},
  year = {2017}
}

@article{Huhtinen2022,
  author = {Huhtinen, K.-E. and Herzog-Arbeitman, J. and Chew, A. and Bernevig, B. A. and T{\"o}rm{\"a}, P.},
  title = {{Revisiting flat band superconductivity: Dependence on minimal quantum metric and band touchings}},
  journal = {Phys. Rev. B},
  volume = {106},
  pages = {014518},
  year = {2022}
}

@article{Roy2014,
  author = {Roy, R.},
  title = {{Band geometry of fractional topological insulators}},
  journal = {Phys. Rev. B},
  volume = {90},
  year = {2014},
  pages = {165139},
  doi = {10.1103/PhysRevB.90.165139}
}

@article{Claassen2015,
  author = {Claassen, M. and Lee, C. H. and Thomale, R. and Qi, X.-L. and Devereaux, T. P.},
  title = {{Position-momentum duality and fractional quantum Hall effect in Chern insulators}},
  journal = {Phys. Rev. Lett.},
  volume = {114},
  year = {2015},
  pages = {236802},
  doi = {10.1103/PhysRevLett.114.236802}
}

@article{WangJ2021,
  author = {Wang, J. and Cano, J. and Millis, A. J. and Liu, Z. and Yang, B.},
  title = {{Exact Landau level description of geometry and interaction in a flatband}},
  journal = {Phys. Rev. Lett.},
  volume = {127},
  year = {2021},
  pages = {246403},
  doi = {10.1103/PhysRevLett.127.246403}
}

@article{Parameswaran2013,
  author = {Parameswaran, S. A. and Roy, R. and Sondhi, S. L.},
  title = {{Fractional quantum Hall physics in topological flat bands}},
  journal = {C. R. Phys.},
  volume = {14},
  year = {2013},
  pages = {816}
}

@article{Provost1980,
  author = {Provost, J. P. and Vallee, G.},
  title = {{Riemannian structure on manifolds of quantum states}},
  journal = {Commun. Math. Phys.},
  volume = {76},
  year = {1980},
  pages = {289},
  doi = {10.1007/BF02193559}
}

@article{Avron1983,
  author = {Avron, J. E. and Seiler, R. and Simon, B.},
  title = {{Homotopy and quantization in condensed matter physics}},
  journal = {Phys. Rev. Lett.},
  volume = {51},
  year = {1983},
  pages = {51},
  doi = {10.1103/PhysRevLett.51.51}
}

@article{Volovik1999,
  author = {Volovik, G. E.},
  title = {{Fermion zero modes on vortices in chiral superconductors}},
  journal = {JETP Lett.},
  volume = {70},
  year = {1999},
  pages = {609}
}

@article{Ivanov2001,
  author = {Ivanov, D. A.},
  title = {{Non-Abelian statistics of half-quantum vortices in $p$-wave superconductors}},
  journal = {Phys. Rev. Lett.},
  volume = {86},
  year = {2001},
  pages = {268},
  doi = {10.1103/PhysRevLett.86.268}
}

@article{Kitaev2006,
  author = {Kitaev, A.},
  title = {{Anyons in an exactly solved model and beyond}},
  journal = {Ann. Phys.},
  volume = {321},
  year = {2006},
  pages = {2},
  doi = {10.1016/j.aop.2005.10.005}
}

@article{Beasley1979,
  author = {Beasley, M. R. and Mooij, J. E. and Orlando, T. P.},
  title = {{Possibility of vortex-antivortex pair dissociation in two-dimensional superconductors}},
  journal = {Phys. Rev. Lett.},
  volume = {42},
  year = {1979},
  pages = {1165},
  doi = {10.1103/PhysRevLett.42.1165}
}

@article{HalperinNelson1979,
  author = {Halperin, B. I. and Nelson, D. R.},
  title = {{Resistive transition in superconducting films}},
  journal = {J. Low Temp. Phys.},
  volume = {36},
  year = {1979},
  pages = {599}
}

@article{Scalapino1993,
  author = {Scalapino, D. J. and White, S. R. and Zhang, S.},
  title = {{Insulator, metal, or superconductor: The criteria}},
  journal = {Phys. Rev. B},
  volume = {47},
  year = {1993},
  pages = {7995},
  doi = {10.1103/PhysRevB.47.7995}
}

@article{MorelAnderson1962,
  author = {Morel, P. and Anderson, P. W.},
  title = {{Calculation of the superconducting state parameters with retarded electron-phonon interaction}},
  journal = {Phys. Rev.},
  volume = {125},
  year = {1962},
  pages = {1263},
  doi = {10.1103/PhysRev.125.1263}
}

@article{Torma2022,
  author = {T{\"o}rm{\"a}, P. and Peotta, S. and Bernevig, B. A.},
  title = {{Superconductivity, superfluidity and quantum geometry in twisted multilayer systems}},
  journal = {Nat. Rev. Phys.},
  volume = {4},
  year = {2022},
  pages = {528},
  doi = {10.1038/s42254-022-00466-y}
}

@article{Wetterich1993,
  author  = {Wetterich, Christof},
  title   = {Exact evolution equation for the effective potential},
  journal = {Phys. Lett. B},
  volume  = {301},
  number  = {1},
  pages   = {90--94},
  year    = {1993},
  doi     = {10.1016/0370-2693(93)90726-X}
}

@article{Salmhofer2001,
  author  = {Salmhofer, Manfred and Honerkamp, Carsten},
  title   = {Fermionic Renormalization Group Flows: Technique and Theory},
  journal = {Prog. Theor. Phys.},
  volume  = {105},
  number  = {1},
  pages   = {1--35},
  year    = {2001},
  doi     = {10.1143/PTP.105.1}
}

@article{Eberlein2014,
  author = {Eberlein, A.},
  title = {{Fermionic two-loop functional renormalization group for correlated fermions: Method and application to the attractive Hubbard model}},
  journal = {Phys. Rev. B},
  volume = {90},
  year = {2014},
  pages = {115125},
  doi = {10.1103/PhysRevB.90.115125}
}

@article{Kugler2018PRL,
  author = {Kugler, F. B. and von Delft, J.},
  title = {{Multiloop functional renormalization group that sums up all parquet diagrams}},
  journal = {Phys. Rev. Lett.},
  volume = {120},
  year = {2018},
  pages = {057403},
  doi = {10.1103/PhysRevLett.120.057403}
}

@article{Kugler2018PRB,
  author = {Kugler, F. B. and von Delft, J.},
  title = {{Multiloop functional renormalization group for general models}},
  journal = {Phys. Rev. B},
  volume = {97},
  year = {2018},
  pages = {035162},
  doi = {10.1103/PhysRevB.97.035162}
}

@article{Hille2020,
  author = {Hille, C. and Kugler, F. B. and Eckhardt, C. J. and He, Y.-Y. and Kauch, A. and Honerkamp, C. and Toschi, A. and Andergassen, S.},
  title = {{Quantitative functional renormalization group description of the two-dimensional Hubbard model}},
  journal = {Phys. Rev. Res.},
  volume = {2},
  year = {2020},
  pages = {033372},
  doi = {10.1103/PhysRevResearch.2.033372}
}

@article{Vilardi2019,
  author = {Vilardi, D. and Taranto, C. and Metzner, W.},
  title = {{Antiferromagnetic and $d$-wave pairing correlations in the strongly interacting two-dimensional Hubbard model from the functional renormalization group}},
  journal = {Phys. Rev. B},
  volume = {99},
  year = {2019},
  pages = {104501},
  doi = {10.1103/PhysRevB.99.104501}
}

@misc{WangT2026,
  author = {Wang, T. and Soejima, T. and Yao, N. Y. and Vishwanath, A. and Zaletel, M. P. and Wang, T. and Parker, D. E.},
  title = {{Repulsion-driven topological superconductivity in twisted MoTe$_2$}},
  eprint = {2611.03833},
  archivePrefix = {arXiv},
  year = {2026}
}

@misc{Li2025,
  author = {Li, C.-T. and Ong, T. and Geier, M. and Lin, H. and Fu, L.},
  title = {{Attention is all you need to solve chiral superconductivity}},
  eprint = {2509.03683},
  archivePrefix = {arXiv},
  year = {2025}
}

@misc{chiralSCFengcheng,
      title={Chiral $p$-Wave Superconductivity Proximate to a Fractional Chern Insulator and a Topological Charge Density Wave in a Moir\'e Chern Band}, 
      author={Yunze Ouyang and Fengcheng Wu},
      year={2026},
      eprint={2610.40469},
      archivePrefix={arXiv},
      primaryClass={cond-mat.supr-con},
      url={https://arxiv.org/abs/2610.40469}, 
}

@misc{ashvin_parker,
      title={Repulsion-Driven Topological Superconductivity in Twisted MoTe$_2$}, 
      author={Tianle Wang and Tomohiro Soejima and Norman Y. Yao and Ashvin Vishwanath and Michael P. Zaletel and Taige Wang and Daniel E. Parker},
      year={2026},
      eprint={2611.03833},
      archivePrefix={arXiv},
      primaryClass={cond-mat.str-el},
      url={https://arxiv.org/abs/2611.03833}, 
}

@article{Taillefumier2008,
  author        = {Taillefumier, M. and Dugaev, V. K. and Canals, B. and Lacroix, C. and Bruno, P.},
  title         = {Chiral two-dimensional electron gas in a periodic magnetic field: Persistent current and quantized anomalous {H}all effect},
  journal       = {Phys. Rev. B},
  volume        = {78},
  pages         = {155330},
  year          = {2008},
  doi           = {10.1103/PhysRevB.78.155330},
  eprint        = {0807.0707},
  archivePrefix = {arXiv}
}

@misc{Klebl2026exchange,
  author        = {Klebl, Lennart and Smailagi\'c, Salahudin V. and Fischer, Ammon and May-Mann, Julian and Millis, Andrew J. and Thomale, Ronny and Helbig, Tobias},
  title         = {Exchange dictates the phase diagram of twisted bilayer {MoTe$_2$}},
  year          = {2026},
  eprint        = {2612.13881},
  archivePrefix = {arXiv},
  primaryClass  = {cond-mat.str-el}
}

@article{Qin2023RTG,
  author  = {Qin, Wei and Huang, Chunli and Wolf, Tobias and Wei, Nemin and Blinov, Igor and MacDonald, Allan H.},
  title   = {Functional Renormalization Group Study of Superconductivity in Rhombohedral Trilayer Graphene},
  journal = {Phys. Rev. Lett.},
  volume  = {130},
  pages   = {146001},
  year    = {2023},
  doi     = {10.1103/PhysRevLett.130.146001}
}

@article{Wagner2024BBG,
  author  = {Wagner, Glenn and Kwan, Yves H. and Bultinck, Nick and Simon, Steven H. and Parameswaran, S. A.},
  title   = {Superconductivity from repulsive interactions in {B}ernal-stacked bilayer graphene},
  journal = {Phys. Rev. B},
  volume  = {110},
  pages   = {214517},
  year    = {2024},
  doi     = {10.1103/PhysRevB.110.214517}
}

\end{document}